\documentclass[sn-mathphys,Numbered]{sn-jnl}% Math and Physical Sciences Reference Style

\usepackage[utf8]{inputenc}
\usepackage{graphicx}
\usepackage{amsmath,amssymb,amsfonts,bm}
\usepackage{mathtools}
\usepackage{multirow}
\usepackage{booktabs}
\usepackage{array}
\usepackage{tabularx}
\usepackage[title]{appendix}
\usepackage{xcolor}
\usepackage{textcomp}
\usepackage{manyfoot}
\usepackage{siunitx}
\usepackage{float,subcaption}

\usepackage{geometry}
\usepackage{placeins}
\usepackage{enumitem}
\usepackage{tikz}
\usetikzlibrary{arrows.meta,calc,positioning}

\usepackage{setspace}
\usepackage{etoolbox}
\makeatletter
\patchcmd{\@maketitle}{\corrauthemail\ifx\authemail}{\corrauthemail\par\fi\ifx\authemail}{}{}
\makeatother
\graphicspath{{figures/}}

\DeclareUnicodeCharacter{00A0}{~}
\DeclareUnicodeCharacter{202F}{\,}
\DeclareUnicodeCharacter{2011}{-}
\DeclareUnicodeCharacter{2013}{--}
\DeclareUnicodeCharacter{2014}{---}
\DeclareUnicodeCharacter{2019}{'}
\DeclareUnicodeCharacter{201C}{``}
\DeclareUnicodeCharacter{201D}{''}
\DeclareUnicodeCharacter{2212}{-}
\DeclareUnicodeCharacter{FB01}{fi}
\DeclareUnicodeCharacter{FB02}{fl}

\newcommand{\CaE}{\mathit{Ca}_E}
\newcommand{\Oh}{\mathit{Oh}}
\newcommand{\tic}{t_{ic}}
\newcommand{\tp}{t_p}
\newcommand{\bu}{\bm{u}}
\newcommand{\bE}{\bm{E}}

\begin{document}
\hypersetup{pdftitle={Peak deformation of a conducting drop under a single electric pulse: Inertial overshoot and impulse scaling},
pdfauthor={Amirhossein Taran and Esmail Dabirian},bookmarksdepth=2}

\title[Peak deformation of a conducting drop under a single electric pulse]{Peak deformation of a conducting drop under a single electric pulse: Inertial overshoot and impulse scaling}

\author*[1]{\fnm{Amirhossein} \sur{Taran}}\email{amirhossein.taran@ucd.ie}
\author[2]{\fnm{Esmail} \sur{Dabirian}}

\affil[1]{\orgdiv{School of Mechanical and Materials Engineering}, \orgname{University College Dublin}, \orgaddress{\city{Dublin}, \country{Ireland}}}
\affil[2]{\orgdiv{Department of Mechanical Engineering}, \orgname{Sari Branch, Islamic Azad University}, \orgaddress{\city{Sari}, \country{Iran}}}

\abstract{\unboldmath
A conducting drop can continue to elongate after an electric pulse ends as the liquid is still moving towards the poles. The peak deformation of an initially spherical drop suspended in a liquid of equal density was investigated using axisymmetric volume-of-fluid simulations. The electric capillary number $\CaE$, the Ohnesorge number $\Oh$, the viscosity ratio and the duration $\tp$ of a single rectangular pulse were varied. The peak was recorded after the pulse in 72 of the 83 cases retained for analysis. Of these, 22 had $\Oh<0.15$ and $\tp<1.5\,\tic$, where $\tic$ is the inertio-capillary time. For these cases, the median ratio of the peak deformation to the deformation at the end of the pulse was 1.56. For delayed peaks at $\Oh<0.2$, the ratio of the peak deformation to the dimensionless electric impulse $\CaE\tp/\tic$ had a mean of 0.83 and a sample standard deviation of 0.10. The inviscid prediction for short pulses was 1.23. Including viscous damping improved the prediction of small deformations. A Gaussian process fitted to 55 simulations predicted the peak deformation with a root-mean-square error of 0.0095 for 15 independent cases and 0.0073 for all 28 cases excluded from the fit. In a separate test at $\Oh=1$, the regression overestimated the pulse duration required to reach a prescribed deformation. The inviscid model predicted that the radius of maximum deformation varied as $\tp^{2/3}$ at a fixed field strength. For the liquid properties considered, this radius was $318~\mu\mathrm{m}$ for a 1 ms pulse, compared with $301~\mu\mathrm{m}$ from the regression. For a 0.3 ms pulse, the corresponding radii were $142$ and $201~\mu\mathrm{m}$.
}

\keywords{Electrohydrodynamics, Drop deformation, Pulsed electric field, Inertial overshoot, Volume of fluid, Gaussian-process regression}

\maketitle

%%%%%%%%%%%%%%%%%%%%%%%%%%%%%%%%%%%%%%%%%%%%%%%%%%%%%%%%%%%%%%%%%%
\section{Introduction}
\label{sec:introduction}

\noindent
In the separation of water from oil, an electric field promotes collisions and coalescence of the water drops. The larger drops settle more rapidly \citep{eow2001,mhatre2015}. At high field strengths, the drops may break up. For example, \citet{vivacqua2015} observed a decrease in the mean drop size when a field of $400~\mathrm{kV\,m^{-1}}$ was applied to trains of water drops in sunflower oil. Shortening the electric pulse limits the deformation. However, owing to the inertia of the two liquids, the drop may continue to elongate after the field is removed. A measurement at the end of the pulse may therefore underestimate the maximum deformation.

\noindent
For periodic electric pulses, \citet{bailesDowling1985} found that the coalescence rate depended on the amplitude, waveform, duty cycle and frequency of the applied voltage. In experiments with water drops in sunflower oil, \citet{mousavi2014} found that the volume of secondary droplets left after coalescence decreased with increasing frequency. They attributed part of this effect to the capillary motion during the interval between pulses. For an isolated drop, \citet{shahmoradi2023} found that the field required for disintegration increased with frequency. \citet{li2017} found numerically that the deformation followed the applied field at low frequencies. At high frequencies, the deformation approached that obtained with a constant field of the same root-mean-square strength. For a given duty cycle, increasing the frequency shortens both the pulse and the time available for the drop to relax between successive pulses.

\noindent
\citet{taylor1964} approximated the shape of a conducting drop in a steady electric field by a spheroid. At the limiting field strength, the length of the spheroid was about $1.9$ times its breadth. Using boundary-integral methods, \citet{dubashMestel2007jfm} and \citet{wangMaSiegel2019} found that the steady solution ceased to exist at an electric capillary number of approximately $0.21$. \citet{haYang2000} showed experimentally that the conducting approximation described the equilibrium deformation of drops with high electrical conductivity in insulating liquids. When the applied field is only slightly above the critical value, the drop may take a long time to break up \citep{dubashMestel2007critical}. The shapes preceding breakup depend on the field strength and the viscosity ratio and include drops with pointed tips and lobes \citep{dubashMestel2007breakup,karyappa2014}. In volume-of-fluid calculations, thin threads and sheets may rupture when their thickness becomes comparable to the cell size \citep{chirco2022}. We therefore restrict the analysis to intact drops for which the peak deformation can be determined.

\noindent
In creeping flow, a slightly deformed drop approaches its equilibrium shape exponentially, with a relaxation time \citep{esmaeeliSharifi2011}
\begin{equation}
\tau=\frac{\mu_c a}{\gamma}
\frac{(19\lambda+16)(2\lambda+3)}{40(\lambda+1)} ,
\label{eq:tauES}
\end{equation}
where $a$ is the initial radius, $\mu_c$ the viscosity of the surrounding liquid, $\gamma$ the interfacial tension and $\lambda$ the ratio of drop to surrounding viscosity. At low viscosities, the liquid may still be moving towards the poles when the drop reaches its equilibrium length. As a result, the deformation can exceed the steady value \citep{lanauze2013,nganguia2016,esmaeeliBehjatian2020}. \citet{he2017} studied the response of water drops in oil to a steady electric field both experimentally and theoretically. \citet{vivacqua2016} treated the drop as a forced, damped oscillator under periodic forcing and related its damping ratio to the Ohnesorge number.

\noindent
\citet{lanauze2016} investigated the relaxation of weakly conducting drops after removing a steady field. In one of their creeping-flow simulations, the drop broke up by end pinching after the field was removed. \citet{stoneBentleyLeal1986} observed that an elongated drop could also break up after the flow stretching it was stopped. \citet{stoneLeal1989subcritical} reduced the flow to a subcritical value. They found that the subsequent motion depended on the deformation of the drop when the flow was reduced. When inertia is appreciable, both the shape of the drop and the velocity of the liquids at the end of the pulse affect the subsequent deformation.

\noindent
Using numerical simulations, \citet{kostin2024} and \citet{kostin2026a} determined the field for irreversible deformation under periodic pulses. They related the transition between low and high frequencies to the period of oscillation and the Ohnesorge number. \citet{chirkov2022} examined how switching off the voltage at or just before contact affected the coalescence of two drops. \citet{sengupta2020} showed that random fluctuations in field strength could cause breakup even when the mean field was below the critical value for a steady field. For a drop initially at rest, it remains unclear how the strength and duration of a single pulse affect the maximum deformation reached during the pulse and the subsequent relaxation.

\noindent
Existing methods couple charge transport to interface advection through level-set and volume-of-fluid schemes \citep{tomar2007,lopezHerrera2011}. Implementations in OpenFOAM have been tested against analytical drop deformations and applied to electrowetting \citep{limaDavila2014,roghair2015}. Agreement with the steady shape does not establish how accurately the rate of relaxation is predicted. We therefore compare the computed and analytical relaxation rates for a slightly deformed drop in the absence of an electric field.

\noindent
In the present work, the deformation of a conducting drop subjected to a single rectangular electric pulse is investigated numerically. The results of the axisymmetric simulations are compared with those of an independent solver for two pulses. Gaussian-process regression is used to estimate the peak deformation and the pulse duration required to reach a prescribed deformation. The predicted peaks are compared with simulations excluded from the fit. A linear model of the drop oscillations is then used to examine the dependence of the peak deformation on the electric impulse. Finally, the initial radius for which the deformation is largest is determined for a given field strength and pulse duration.

%%%%%%%%%%%%%%%%%%%%%%%%%%%%%%%%%%%%%%%%%%%%%%%%%%%%%%%%%%%%%%%%%%

%%%%%%%%%%%%%%%%%%%%%%%%%%%%%%%%%%%%%%%%%%%%%%%%%%%%%%%%%%%%%%%%%%
%%%%%%%%%%%%%%%%%%%%%%%%%%%%%%%%%%%%%%%%%%%%%%%%%%%%%%%%%%%%%%%%%%
\section{Problem statement}
\label{sec:problem}
%%%%%%%%%%%%%%%%%%%%%%%%%%%%%%%%%%%%%%%%%%%%%%%%%%%%%%%%%%%%%%%%%%

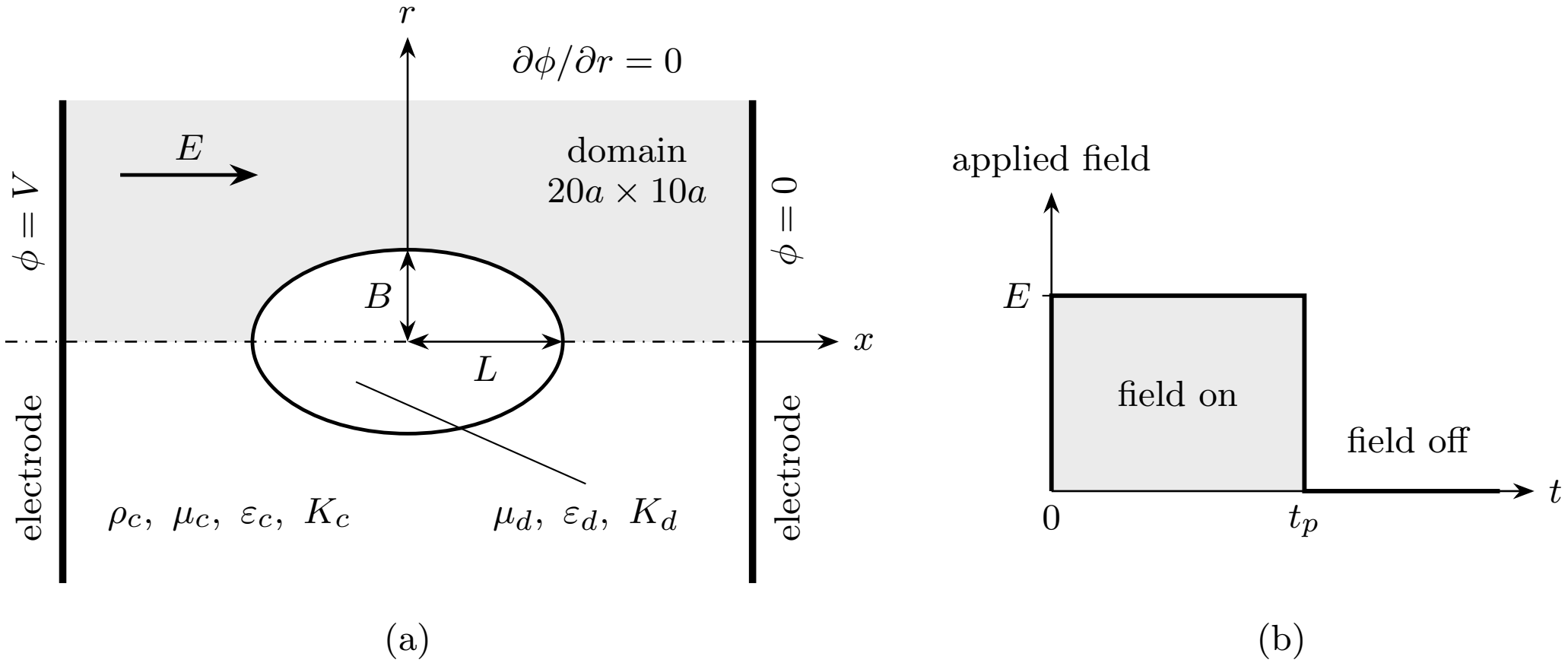
\begin{figure}[!ht]
\centering
\begin{tikzpicture}[>=Stealth, font=\small]
% (a) configuration
\begin{scope}
  \fill[black!8] (-3.0,0) rectangle (3.0,2.1);
  \draw[line width=1.8pt] (-3.0,-2.1) -- (-3.0,2.1);
  \draw[line width=1.8pt] (3.0,-2.1) -- (3.0,2.1);
  \draw[line width=0.9pt, fill=white] (0,0) ellipse (1.35 and 0.80);
  \draw[dash dot, line width=0.5pt] (-3.5,0) -- (0,0);
  \draw[dash dot, line width=0.5pt] (1.35,0) -- (3.0,0);
  \draw[->, line width=0.5pt] (3.0,0) -- (3.75,0) node[right] {$x$};
  \draw[->, line width=0.5pt] (0,0.80) -- (0,2.65) node[above] {$r$};
  \draw[<->, line width=0.5pt] (0,0) -- (1.35,0) node[midway, below] {$L$};
  \draw[<->, line width=0.5pt] (0,0) -- (0,0.80) node[midway, left] {$B$};
  \draw[->, line width=0.9pt] (-2.5,1.45) -- (-1.3,1.45) node[midway, above] {$E$};
  \node at (-1.55,-1.50) {$\rho_c,\ \mu_c,\ \varepsilon_c,\ K_c$};
  \node (dropprops) at (1.55,-1.50) {$\mu_d,\ \varepsilon_d,\ K_d$};
  \draw[line width=0.4pt] (dropprops.north) -- (-0.45,-0.35);
  \node[rotate=90] at (-3.3,-1.1) {electrode};
  \node[rotate=90] at (3.3,-1.1) {electrode};
  \node[rotate=90] at (-3.3,1.05) {$\phi = V$};
  \node[rotate=90] at (3.3,1.05) {$\phi = 0$};
  \node at (1.65,2.42) {$\partial \phi / \partial r = 0$};
  \node at (1.91,1.67) {domain};
  \node at (1.91,1.30) {$20a \times 10a$};
  \node at (0,-2.6) {(a)};
\end{scope}
% (b) pulse
\begin{scope}[xshift=5.6cm, yshift=-1.3cm]
  \fill[black!8] (0,0) rectangle (2.2,1.7);
  \draw[->, line width=0.5pt] (0,0) -- (4.2,0) node[right] {$t$};
  \draw[->, line width=0.5pt] (0,0) -- (0,2.6) node[above] {applied field};
  \draw[line width=1.1pt] (0,0) -- (0,1.7) -- (2.2,1.7) -- (2.2,0) -- (3.9,0);
  \draw[line width=0.4pt] (-0.08,1.7) -- (0.08,1.7);
  \node[left] at (-0.05,1.7) {$E$};
  \node[below] at (0,0) {$0$};
  \node[below] at (2.2,0) {$\tp$};
  \node at (1.1,0.85) {field on};
  \node at (3.1,0.45) {field off};
  \node at (2.0,-1.3) {(b)};
\end{scope}
\end{tikzpicture}
\caption{(a) A drop between two plane electrodes, deformed by a uniform field along the axis of symmetry $x$. $L$ is the half-length of the drop along the field and $B$ is its radius at the equator. The two liquids have the same density $\rho_c$. The shaded upper half of the meridian plane is the computational domain. While the field is on, one electrode is held at the potential $V$ and the other at zero. The sketch is not to scale. (b) The applied field is a single rectangular pulse of strength $E$ and duration $\tp$.}
\label{fig:schematic}
\end{figure}

\noindent
A drop of radius $a$ is suspended in a second, immiscible liquid between two plane electrodes, as sketched in Figure~\ref{fig:schematic}. The drop is initially spherical and at rest, and it carries no net charge. At $t = 0$ a uniform electric field of strength $E$ is applied along the axis of symmetry, and at $t = \tp$ it is removed by grounding both electrodes. The field is therefore a single rectangular pulse of duration $\tp$. Gravity is neglected, and the flow is assumed to remain axisymmetric.

\subsection{Governing equations}
\label{sec:problem_equations}

\noindent
Both liquids are Newtonian and incompressible, and the electric problem follows the leaky-dielectric model of \citet{melcherTaylor1969}, reviewed by \citet{saville1997}. With velocity $\bu$, pressure $p$, density $\rho$ and viscosity $\mu$, the motion of the two liquids is governed by
\begin{equation}
\nabla \cdot \bu = 0, \qquad
\rho \left( \frac{\partial \bu}{\partial t} + \bu \cdot \nabla \bu \right) =
- \nabla p + \nabla \cdot \left[ \mu \left( \nabla \bu + \nabla \bu^{T} \right) \right]
+ \gamma \kappa \delta_s \bm{n} + \nabla \cdot \bm{T}^{E},
\label{eq:momentum}
\end{equation}
where $\gamma$ is the interfacial tension, $\kappa$ is the curvature of the interface, $\bm{n}$ is its unit normal, and $\delta_s$ is the Dirac distribution that places the surface tension force on the interface. The electric force is the divergence of the Maxwell stress tensor,
\begin{equation}
\bm{T}^{E} = \varepsilon \left( \bE \bE - \tfrac{1}{2} |\bE|^2 \bm{I} \right), \qquad \bE = - \nabla \phi,
\label{eq:maxwell}
\end{equation}
where $\varepsilon$ is the permittivity, $\bE$ is the electric field and $\phi$ is the electric potential. The potential and the volume charge density $q$ follow from Gauss's law and from the conservation of charge,
\begin{equation}
\nabla \cdot \left( \varepsilon \nabla \phi \right) = - q, \qquad
\frac{\partial q}{\partial t} + \nabla \cdot \left( q \bu \right) = \nabla \cdot \left( K \nabla \phi \right),
\label{eq:charge}
\end{equation}
where $K$ is the electrical conductivity. Charge is carried by ohmic conduction and by the flow. The subscripts $d$ and $c$ denote the properties of the drop and the surrounding liquid, respectively.

\noindent
We approximate a conducting drop by fixing $K_d/K_c=10^4$, $\varepsilon_d/\varepsilon_c=2$ and $K_c\tic/\varepsilon_c=3.1623$, where $\tic=\sqrt{\rho_c a^3/\gamma}$ is the inertio-capillary time. For an initially spherical drop, the characteristic time for charge to accumulate at the interface is the Maxwell--Wagner time \citep{lanauze2013},
\begin{equation}
t_{\mathrm{MW}}=\frac{\varepsilon_d+2\varepsilon_c}{K_d+2K_c},
\qquad \frac{t_{\mathrm{MW}}}{\tic}\simeq 1.26\times10^{-4}.
\label{eq:mw}
\end{equation}
Even the shortest pulse lasts approximately $790\,t_{\mathrm{MW}}$. Thus, for most of the pulse, the electric field inside the drop is weak and the electric traction acts mainly normal to the interface. Section~\ref{sec:ver_forced} tests the sensitivity of the peak to conductivity for a strongly deformed drop.

\subsection{Dimensionless groups and drop deformation}
\label{sec:problem_groups}

\noindent
We scale length by $a$ and time by $\tic$. With equal densities and the electrical parameters fixed, we vary four dimensionless groups,
\begin{equation}
\CaE = \frac{\varepsilon_c E^2 a}{\gamma}, \qquad
\Oh = \frac{\mu_c}{\sqrt{\rho_c \gamma a}}, \qquad
\lambda = \frac{\mu_d}{\mu_c}, \qquad
T=\frac{\tp}{\tic}.
\label{eq:groups}
\end{equation}
The electric capillary number $\CaE$ is the ratio of the electric stress to the capillary pressure. The Ohnesorge number $\Oh$ compares viscous forces in the surrounding liquid with inertial and capillary forces. The viscosity ratio and dimensionless pulse duration are denoted by $\lambda$ and $T$, respectively.

\noindent
The deformation $D$ and its maximum value $D_{\max}$ are defined in terms of the axial half-length $L$ and the equatorial radius $B$ shown in Figure~\ref{fig:schematic},
\begin{equation}
D(t)=\frac{L(t)-B(t)}{L(t)+B(t)},\qquad D_{\max}=\max_{t\geq 0}D(t).
\label{eq:deformation}
\end{equation}
If the drop narrows at its centre, the equatorial radius can be smaller than the largest transverse radius. This difference affects the comparison of the two numerical solutions in Section~\ref{sec:crosscode}. We estimate $D_{\max}$ from the largest recorded value during the pulse and subsequent motion. Section~\ref{sec:pd_surrogate} describes when we stop recording and which cases we retain.

\noindent
The field strengths in Table~\ref{tab:ranges} lie on either side of the static threshold for loss of equilibrium, taken as $\CaE=0.204$ \citep{dubashMestel2007jfm}. The range of viscosities covers both weakly and strongly damped motion. In all cases the viscosity of the drop is less than or equal to that of the surrounding liquid. We compare the pulse durations required to reach three prescribed deformations, $D_s=0.1$, $0.2$ and $0.3$. None of these values defines the onset of breakup.

\begin{table}[!ht]
\centering
\small
\caption{Ranges of the four inputs and the scale on which each is sampled.}
\label{tab:ranges}
\setlength{\tabcolsep}{8pt}
\renewcommand{\arraystretch}{1.30}
\begin{tabular}{l l l l}
\toprule
Input & Symbol & Range & Scale \\
\midrule
Electric capillary number & $\CaE$ & $0.05$ to $0.5$ & linear \\
Ohnesorge number & $\Oh$ & $0.05$ to $3$ & logarithmic \\
Viscosity ratio & $\lambda$ & $0.01$ to $1$ & logarithmic \\
Pulse length & $\tp/\tic$ & $0.1$ to $10$ & logarithmic \\
\bottomrule
\end{tabular}
\end{table}

%%%%%%%%%%%%%%%%%%%%%%%%%%%%%%%%%%%%%%%%%%%%%%%%%%%%%%%%%%%%%%%%%%

%%%%%%%%%%%%%%%%%%%%%%%%%%%%%%%%%%%%%%%%%%%%%%%%%%%%%%%%%%%%%%%%%%
%%%%%%%%%%%%%%%%%%%%%%%%%%%%%%%%%%%%%%%%%%%%%%%%%%%%%%%%%%%%%%%%%%
\section{Numerical method}
\label{sec:method}
%%%%%%%%%%%%%%%%%%%%%%%%%%%%%%%%%%%%%%%%%%%%%%%%%%%%%%%%%%%%%%%%%%

\noindent
Equations~\eqref{eq:momentum} to \eqref{eq:charge} are solved with interDielectricFoam, a solver written by the authors with the open-source finite-volume library OpenFOAM v2312. It extends the two-phase solver interFoam \citep{deshpande2012}. The two liquids are described by one set of equations on a fixed mesh, and the volume fraction $\alpha$ of the drop liquid marks the interface. The volume fraction is advected using a bounded algebraic scheme with an interface-compression flux. The pressure and velocity are coupled using the PIMPLE algorithm with three pressure corrections per time step.

\subsection{Electric problem}
\label{sec:method_electric}

\noindent
The charge density and the potential are advanced after each update of the volume fraction. Convection of the charge with the flow gives an intermediate charge density $q^*$. Ohmic conduction is then treated implicitly and combined with Gauss's law. Writing the conduction step as $q^{n+1} = q^* + \Delta t\, \nabla \cdot (K \nabla \phi^{n+1})$ and replacing $q^{n+1}$ with Gauss's law gives one equation for the new potential,
\begin{equation}
\nabla \cdot \left[ \left( \varepsilon + \Delta t\, K \right) \nabla \phi^{n+1} \right] = - q^*,
\label{eq:implicitCharge}
\end{equation}
after which the charge density follows from Gauss's law with the same face coefficients. Treating conduction implicitly removes the restriction it would otherwise impose on the time step. The time step resolves the motion of the interface on the capillary time scale. The initial charging of the drop occurs over a much shorter time (Equation~\eqref{eq:mw}) and is not resolved.

\noindent
At the cell centres and faces, the permittivity and conductivity are calculated using the harmonic mean of the values in the two liquids, weighted by the volume fraction. The electric force is evaluated on the cell faces as $q E_n - \tfrac{1}{2} |\bE|^2\, \partial \varepsilon / \partial n$, where $E_n$ is the component of the field normal to the face. This is the divergence of the Maxwell stress of Equation~\eqref{eq:maxwell} written as a force density. It enters the pressure equation together with the surface tension force, so that the two forces and the pressure gradient are discretised in the same way.

\subsection{Surface tension}
\label{sec:method_tension}

\noindent
Surface tension is included as a force $\gamma \kappa \nabla \alpha$ concentrated at the interface \citep{brackbill1992}. In interFoam the curvature $\kappa$ is computed from the volume fraction itself, which changes from zero to one over a few cells. Section~\ref{sec:ver_curvature} shows that a slightly deformed drop relaxes too slowly with this discretisation. We therefore calculate the curvature from a level set, following the coupled volume-of-fluid and level-set method of \citet{albadawi2013} as implemented by \citet{taran2026interLevelSetFoam}.

\noindent
At each time step, the signed distance $d$ from the interface is reconstructed from the volume fraction. The initial estimate is $d_0 = (2\alpha - 1)\, 0.75\,h$, where $h$ is the cell size at the interface. The distance function is obtained by solving the following equation in pseudo-time $\tilde{t}$,
\begin{equation}
\frac{\partial d}{\partial \tilde{t}} = \mathrm{sign}(d_0) \left( 1 - |\nabla d| \right),
\label{eq:redistance}
\end{equation}
using $N$ explicit steps of size $0.1\,h$. This procedure is referred to as re-distancing. The curvature is $\kappa = -\nabla \cdot (\nabla d / |\nabla d|)$, and the force is $\gamma \kappa \nabla H$, where $H$ is a smoothed step function of $d$ with a half-width of $1.5\,h$. The level set thus determines the curvature and the distribution of the surface tension force. Mass conservation and the material properties are still based on the volume fraction.

\noindent
\citet{albadawi2013} determined the number of re-distancing steps by dividing the half-width of the smoothed step function by the pseudo-time step. For the values given above, this gives $N = 15$. Section~\ref{sec:ver_curvature} shows that $N=40$ recovers the small-deformation relaxation time to within $2\%$ in our tests. We use this value for the pulse simulations.

\subsection{Time step}
\label{sec:method_timestep}

\noindent
The time step is adapted so that the Courant number stays below $0.5$, and below $0.25$ at the interface. Surface tension is explicit, so the time step is also kept below half of the capillary limit $\sqrt{\bar{\rho}\, h^3 / (2 \pi \gamma)}$, where $\bar{\rho}$ is the mean density \citep{brackbill1992,dennerVanWachem2015}. In all the cases considered, the capillary limit imposes the more restrictive condition on the time step.

\subsection{Domain, mesh and boundary conditions}
\label{sec:method_domain}

\noindent
The axisymmetric problem is solved on a wedge mesh one cell thick in the azimuthal direction. The axis $x$ runs along the field and $r$ is the radial coordinate, with the centre of the drop at the origin. The domain is $-10a \le x \le 10a$ and $0 \le r \le 10a$, with the two electrodes at $x = \pm 10a$. A block $|x| \le 2a$, $r \le 2a$ around the drop has a uniform cell size of $a/40$. Outside this block the cells grow by at most $10\%$ from one cell to the next. The mesh has $27\,378$ cells. Section~\ref{sec:ver_forced} gives the effect of the cell size on the peak deformation.

\noindent
During the pulse, one electrode is grounded and the potential of the other is set to give an electric field of strength $E$. Both electrodes are grounded at the end of the pulse. The outer radial boundary has zero normal gradient of the potential and of the velocity, and the electrodes are no-slip walls. Section~\ref{sec:ver_forced} quantifies the change in peak deformation when the electrodes and the outer boundary are moved to $20a$.

\subsection{Deformation of the drop}
\label{sec:method_deformation}

\noindent
The position of the interface is obtained by linear interpolation between cell centres to locate $\alpha=0.5$. The half-length $L$ is measured along the axis of symmetry and the equatorial radius $B$ in the plane $x = 0$. The deformation $D$ of Equation~\eqref{eq:deformation} is evaluated every $0.05\,\tic$, and the peak deformation of a run is the largest of these values. We linearly interpolate $D(t)$ to obtain $D(\tp)$ when switch-off falls between outputs. The time at which the largest value is recorded is taken as the time of the peak. A delay shorter than the sampling interval is therefore difficult to distinguish from a peak at switch-off.

%%%%%%%%%%%%%%%%%%%%%%%%%%%%%%%%%%%%%%%%%%%%%%%%%%%%%%%%%%%%%%%%%%

%%%%%%%%%%%%%%%%%%%%%%%%%%%%%%%%%%%%%%%%%%%%%%%%%%%%%%%%%%%%%%%%%%
\FloatBarrier
%%%%%%%%%%%%%%%%%%%%%%%%%%%%%%%%%%%%%%%%%%%%%%%%%%%%%%%%%%%%%%%%%%
\section{Verification}
\label{sec:verification}
%%%%%%%%%%%%%%%%%%%%%%%%%%%%%%%%%%%%%%%%%%%%%%%%%%%%%%%%%%%%%%%%%%

\noindent
The curvature calculation is first assessed from the relaxation of a slightly deformed drop in the absence of an electric field. For a drop subjected to an electric pulse, we then examine the effects of cell size, conductivity ratio and domain size. Finally, we compare the deformation histories obtained with interDielectricFoam and Basilisk. Unless stated otherwise, the domain of Section~\ref{sec:method_domain} is used.

\subsection{Surface tension with no field}
\label{sec:ver_curvature}

\begin{figure}[!ht]
\centering
\includegraphics[width=\textwidth]{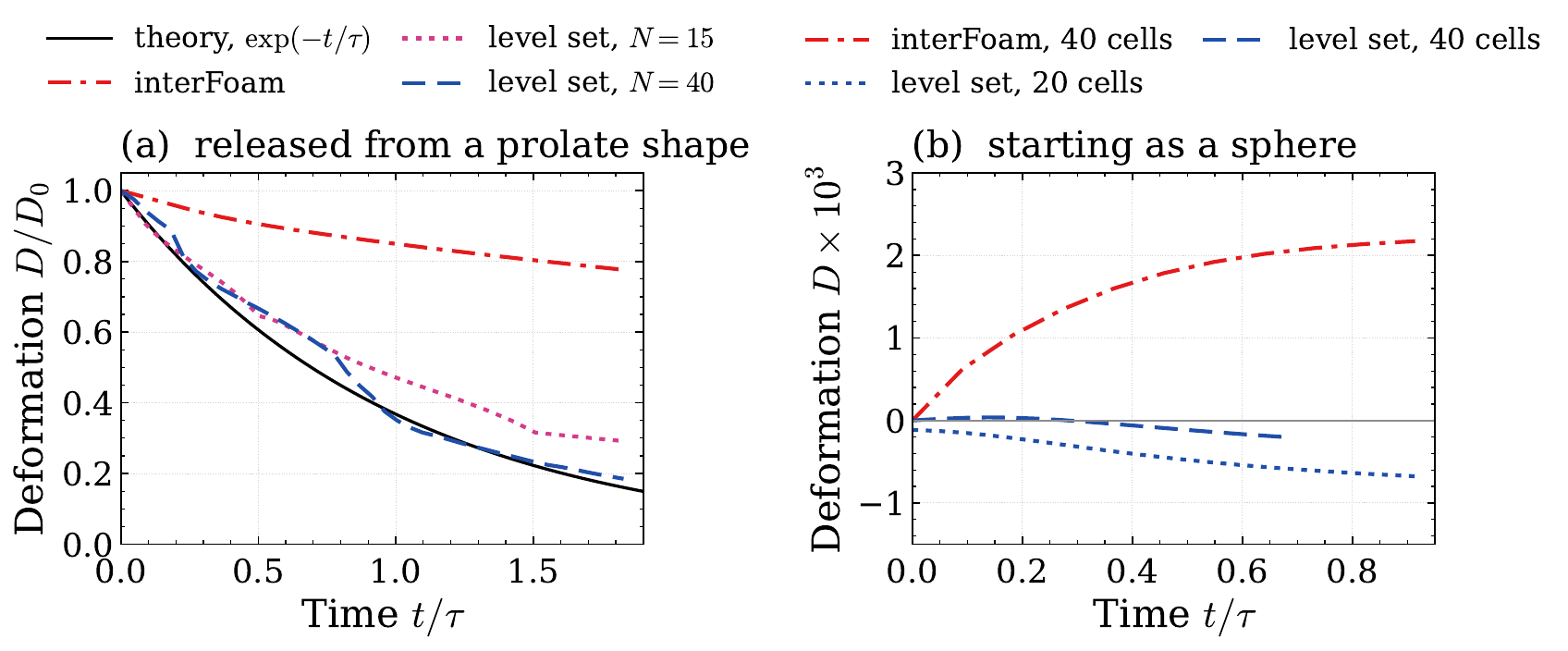}
\caption{Deformation in the absence of an electric field for $\lambda = 1$ and $\Oh = 3.16$. (a) Relaxation of a slightly prolate drop at $40$ cells per radius. The results for the curvature of interFoam and the level-set curvature with $N = 15$ and $N = 40$ are compared with the creeping-flow solution. (b) Initially spherical drop at $40$ cells per radius for interFoam and at $20$ and $40$ cells per radius for the level set with $N = 40$. The level-set calculation at $40$ cells per radius ends at $0.7\,\tau$. Red denotes the curvature of interFoam and blue the level-set curvature with $N = 40$.}
\label{fig:curvatureCheck}
\end{figure}

\noindent
A drop with $\lambda = 1$ and $\Oh = 3.16$ is released from a slightly prolate shape with $D_0 = 0.049$ and no field. In creeping flow it returns to a sphere exponentially, with the time constant $\tau$ of Equation~\eqref{eq:tauES}. Figure~\ref{fig:curvatureCheck}(a) compares the computed deformation with this result at $40$ cells per radius.

\noindent
When the curvature is calculated from the volume fraction in interFoam, $D$ falls from $0.049$ to $0.038$ in $1.8\,\tau$. The creeping-flow prediction at that time is $0.0081$. Fitting an exponential with a constant offset to the computed deformation gives an asymptotic value of $0.034$. The computed deformation therefore decays too slowly. The record is too short to determine whether the drop eventually returns to a sphere. Relaxation depends on the small difference between the curvatures at the poles and at the equator. An error in either curvature affects the pressure difference that drives the flow. Errors in the pressure jump across the interface were also reported by \citet{deshpande2012} in a static two-dimensional test.

\noindent
With the level-set treatment, the fitted decay time depends on the number $N$ of re-distancing steps (Table~\ref{tab:ver_curvature}). At $N=15$ the fitted times exceed the creeping-flow prediction by $30\%$ and $41\%$ at 20 and 40 cells per radius, respectively. Increasing $N$ to 40 reduces the discrepancy to $2\%$ or less at both resolutions. The differences between the two methods include the effects of both curvature and the distribution of the surface tension force, as described in Section~\ref{sec:method_tension}.

\begin{table}[!ht]
\centering
\small
\caption{Relaxation of a slightly deformed drop with no field, for $\lambda = 1$ and $\Oh = 3.16$. Ratio of the time constant fitted over $1.8\,\tau$ to the time constant $\tau$ of Equation~\eqref{eq:tauES}. For interFoam a single exponential with zero offset provides a poor description of the decay.}
\label{tab:ver_curvature}
\setlength{\tabcolsep}{8pt}
\renewcommand{\arraystretch}{1.30}
\begin{tabular}{l c c c}
\toprule
Curvature & Cells per radius & Steps $N$ & Fitted time constant / $\tau$ \\
\midrule
interFoam & $40$ &  & Not reported \\
Level set & $20$ & $15$ & $1.30$ \\
Level set & $40$ & $15$ & $1.41$ \\
Level set & $20$ & $40$ & $0.98$ \\
Level set & $40$ & $40$ & $1.02$ \\
\bottomrule
\end{tabular}
\end{table}

\noindent
Figure~\ref{fig:curvatureCheck}(b) shows a drop that starts as a sphere. With the curvature calculated by interFoam, the deformation reaches $0.002$ after $0.9\,\tau$ and is still growing. With the level-set curvature and $N = 40$ the deformation stays below $7\times10^{-4}$ in magnitude at $20$ cells per radius and below $2.1\times10^{-4}$ at $40$.

\subsection{Response to a field}
\label{sec:ver_forced}

\noindent
The effect of the numerical parameters is examined for the inertial pulse of Section~\ref{sec:pd_response}, with $\CaE = 0.4$, $\Oh = 0.1$, $\lambda = 0.1$ and $\tp = 1.25\,\tic$. The half-length of the drop reaches $1.80\,a$, placing the poles close to the edge of the uniform mesh. The cell size, conductivity ratio and distance to the boundaries are varied separately (Table~\ref{tab:ver_pulse}).

\begin{table}[!ht]
\centering
\small
\caption{Test pulse with $\CaE = 0.4$, $\Oh = 0.1$, $\lambda = 0.1$ and $\tp = 1.25\,\tic$. The deformation at the end of the pulse, the peak deformation and the time of the peak are compared for three cell sizes, three conductivity ratios and two domain sizes. The electrodes and the outer radial boundary are equidistant from the drop centre.}
\label{tab:ver_pulse}
\setlength{\tabcolsep}{7pt}
\renewcommand{\arraystretch}{1.30}
\begin{tabular}{c c c c c c}
\toprule
Cells per radius & $K_d/K_c$ & Electrodes at & $D(\tp)$ & $D_{\max}$ & Time of the peak, $t/\tic$ \\
\midrule
$20$ & $10^4$ & $10a$ & $0.360$ & $0.427$ & $1.75$ \\
$30$ & $10^4$ & $10a$ & $0.368$ & $0.440$ & $1.85$ \\
$40$ & $10^4$ & $10a$ & $0.374$ & $0.445$ & $1.80$ \\
$30$ & $10^3$ & $10a$ & $0.366$ & $0.435$ & $1.90$ \\
$30$ & $10^5$ & $10a$ & $0.369$ & $0.441$ & $1.85$ \\
$30$ & $10^4$ & $20a$ & $0.368$ & $0.439$ & $1.85$ \\
\bottomrule
\end{tabular}
\end{table}

\noindent
The peak deformation rises by $0.013$ from $20$ to $30$ cells per radius, and by $0.005$ from $30$ to $40$. The deformation at the end of the pulse follows the same trend. In the three runs the peak is reached between $1.75\,\tic$ and $1.85\,\tic$. The runs of Section~\ref{sec:peakDeformation} use $40$ cells per radius.

\noindent
At 30 cells per radius, raising $K_d/K_c$ from $10^3$ to $10^4$ changes the peak by $0.005$. Increasing it further to $10^5$ changes the peak by only $0.001$. Doubling the distance to the outer boundaries changes the peak by $-0.001$. None of these changes exceeds the increase in peak deformation obtained by refining the mesh from 30 to 40 cells per radius. The tests support the conducting approximation for this pulse.

\noindent
For a steady field with $\CaE=0.1$, the spheroidal approximation of \citet{taylor1964} gives $D=0.0694$. At $t=12\,\tic$, with $\Oh=0.5$ and $\lambda=1$, the computed values are $0.0694$, $0.0656$ and $0.0689$ at 20, 30 and 40 cells per radius. The deformation first decreases and then increases with mesh refinement, so the order of convergence cannot be estimated reliably. We use the spread of approximately $0.004$ as a reference when assessing small changes in deformation.

\noindent
For drops of high electrical conductivity, \citet[Table~2]{haYang2000} reported an average critical electric capillary number of $0.214$ over experiments NN1--NN7, compared with the steady theoretical range of about $0.204$--$0.21$ discussed above. These measurements refer to the loss of equilibrium in a steady field. No experimental comparison was made in the present work for the peak deformation following a single pulse.

\subsection{Comparison with an independent solver}
\label{sec:crosscode}

\begin{figure}[!ht]
\centering
\includegraphics[width=\textwidth]{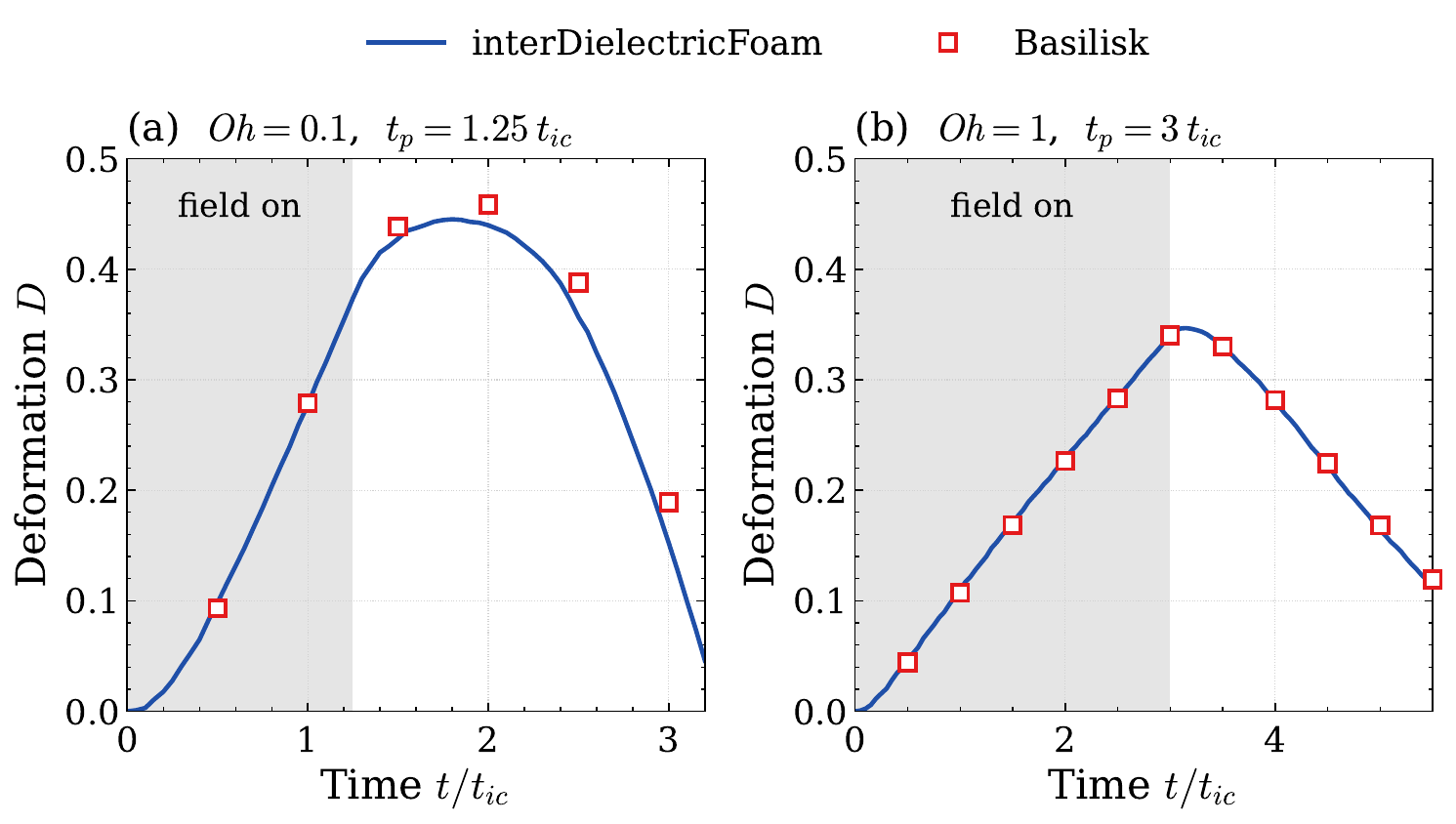}
\caption{Deformation against time for two pulses with $\CaE = 0.4$ and $\lambda = 0.1$, computed with interDielectricFoam at $40$ cells per radius and with Basilisk at $51$ cells per radius. (a) $\Oh = 0.1$ and $\tp = 1.25\,\tic$. (b) $\Oh = 1$ and $\tp = 3\,\tic$. The Basilisk values are measured on the interfaces stored every $0.5\,\tic$. The field is on in the shaded interval.}
\label{fig:codeComparison}
\end{figure}

\noindent
We computed both pulses of Section~\ref{sec:pd_response} with Basilisk (\url{https://basilisk.fr}). This solver uses adaptive quadtree refinement, geometric volume-of-fluid advection, height-function curvature \citep{popinet2009} and a charge-conservative electric scheme \citep{lopezHerrera2011}. We matched the dimensionless groups, electrical properties and electrode spacing. Basilisk uses mid-plane symmetry and a cell size of approximately $a/51$ near the interface. At the outer radial boundary it prescribes the undisturbed potential and zero normal flux, whereas the OpenFOAM domain uses zero normal gradients of potential and velocity. Figure~\ref{fig:codeComparison} uses $L$ and the equatorial radius $B$ measured from the Basilisk interfaces stored every $0.5\,\tic$.

\noindent
For the viscous pulse, the difference in deformation is less than $0.005$ at each time for which both solvers stored the interface. Both give a deformation of $0.340$ at the end of the pulse. For the inertial pulse the two codes agree within $0.005$ up to $t = 1.0\,\tic$. Basilisk gives the larger deformation afterwards. The difference is $0.011$ at $1.5\,\tic$ and $0.019$ at $2.0\,\tic$, on either side of the peak, and it grows to $0.037$ at $3.0\,\tic$, where the deformation falls steeply. The drop starts to retract earlier in interDielectricFoam than in Basilisk. Its half-length at $2.0\,\tic$ is $1.72\,a$, against $1.76\,a$ in Basilisk.

\noindent
Basilisk also records the half-length and the largest radius of the drop every $0.05\,\tic$. For the viscous pulse, the largest radius coincides with the equatorial radius at $x = 0$ in every stored profile. The peak deformation obtained from this record is $0.347$ at $3.15\,\tic$, in agreement with interDielectricFoam. In the inertial case the stored interfaces at $2.0\,\tic$ and $2.5\,\tic$ are thinner at the middle of the drop than near its ends. Substituting the largest radius for $B$ in Equation~\eqref{eq:deformation} therefore gives a lower bound on the deformation. The maximum of this lower bound is $0.460$ at $1.85\,\tic$. The peak obtained with interDielectricFoam is $0.445$ at $1.80\,\tic$.

\noindent
The difference of about $0.02$ near the inertial peak exceeds the $0.005$ change between the two finest OpenFOAM meshes. The comparison includes differences in resolution, interface treatment, boundary conditions and the timing of the response. The difference between the two solutions is specific to this pulse. The interpolation errors reported in the following section are calculated relative to the interDielectricFoam results.

%%%%%%%%%%%%%%%%%%%%%%%%%%%%%%%%%%%%%%%%%%%%%%%%%%%%%%%%%%%%%%%%%%

%%%%%%%%%%%%%%%%%%%%%%%%%%%%%%%%%%%%%%%%%%%%%%%%%%%%%%%%%%%%%%%%%%
\section{Peak deformation under a single pulse}
\label{sec:peakDeformation}

\subsection{Elongation after switch-off}
\label{sec:pd_response}

\begin{figure}[!ht]
\centering
\includegraphics[width=\textwidth]{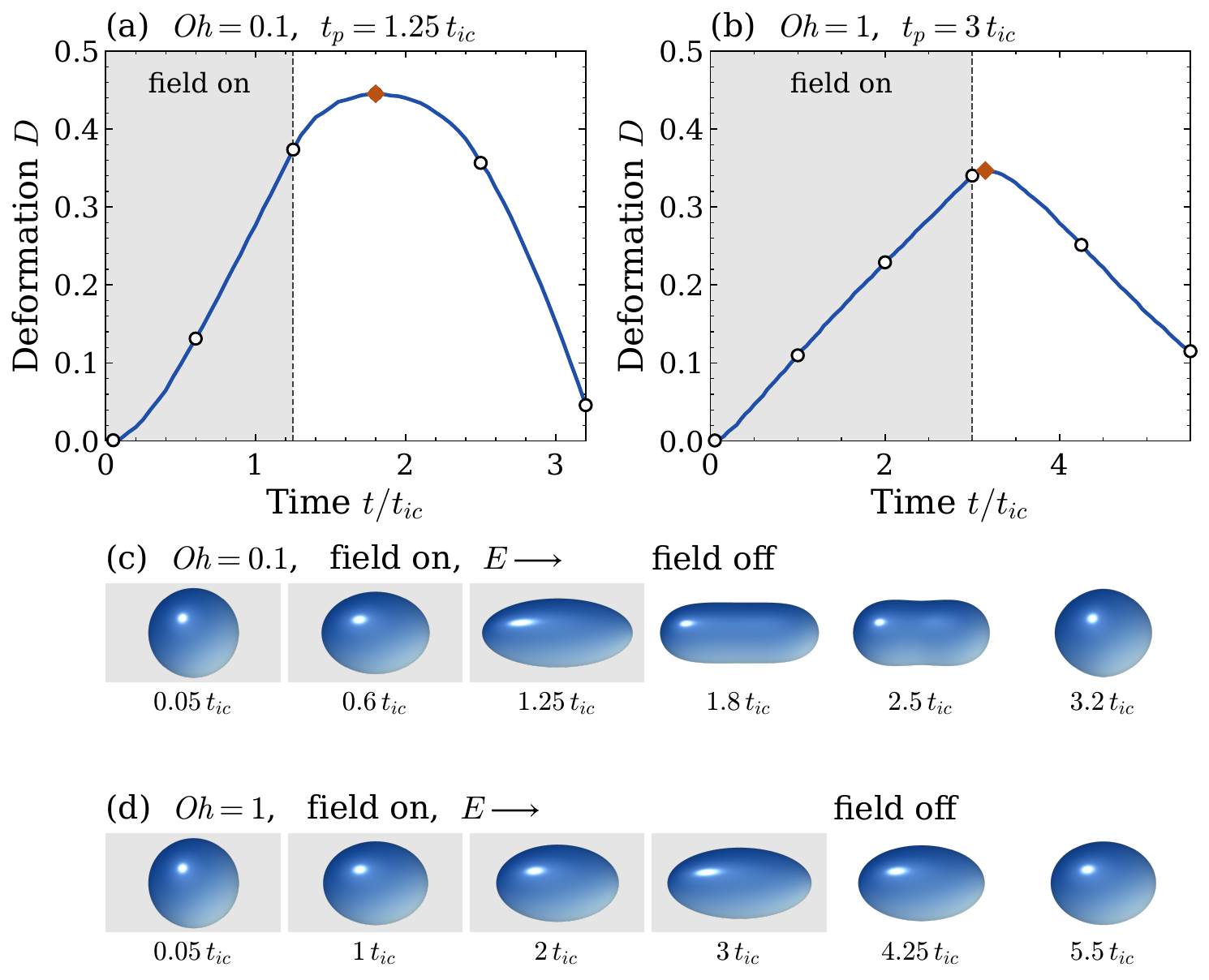}
\caption{Response to a rectangular pulse with $\CaE=0.4$ and $\lambda=0.1$. (a) $\Oh=0.1$, $T=1.25$. (b) $\Oh=1$, $T=3$. The shaded interval ends at switch-off (vertical dashed line). Diamonds mark the peak. Circles give the times of the profiles in (c) and (d), drawn from the interface at a common scale. The field acts along the horizontal axis.}
\label{fig:pulseResponse}
\end{figure}

\noindent
Figure~\ref{fig:pulseResponse} compares two pulses at $\CaE=0.4$, nearly twice the static threshold, and $\lambda=0.1$. For $\Oh=0.1$ and a pulse duration of $T=1.25$, the deformation at the end of the pulse is $0.374$. The liquid continues to move towards the poles and the deformation rises to $0.445$ at $t=1.80\,\tic$, a further increase of $19\%$. The drop is almost cylindrical with rounded ends near the peak. During retraction a shallow waist develops, visible at $2.50\,\tic$.

\noindent
At $\Oh=1$ the longer pulse, $T=3$, produces a similar deformation at switch-off ($0.340$), but the peak is only $0.347$ and occurs $0.15\,\tic$ later. The drop remains close to a spheroid. The increase in deformation after switch-off is smaller in the second case. Since the pulse duration also differs between the two cases, the difference cannot be attributed to viscosity alone.

\subsection{Determination of the peak deformation}
\label{sec:pd_surrogate}

\noindent
We performed 100 simulations over the parameter ranges given in Table~\ref{tab:ranges}, in addition to the verification runs. In each case, the drop was initially spherical and at rest. The simulations were scheduled to run until $\tp+3\,\tic$. Starting $0.3\,\tic$ after the pulse ended, we checked the decrease in deformation at each output time. Let $D_{\mathrm{max,run}}$ denote the largest deformation recorded up to that time. The solver was asked to stop when both of the last two values were below this maximum by more than $\max(0.004,0.05D_{\mathrm{max,run}})$. This criterion does not exclude a later, larger peak or determine the final shape of the drop.

\noindent
Simulations were also stopped if $L$ exceeded $1.9a$, just inside the edge of the uniform mesh. Fifteen runs reached this limit with $D$ between $0.443$ and $0.476$. These values provide lower bounds on the peak deformation. We excluded two further runs in which a one-cell-wide thread appeared at the poles or a one-cell-thick sheet appeared near the equator. In these two runs, $L$ or $B$ differed by more than $0.02a$ from an independent estimate obtained by integrating the volume fraction along the axial row or the equatorial columns. In all other runs the differences were at most $0.013a$. At this resolution, it is unclear whether either drop would break up. In particular, the thread at $\CaE=0.202$, $\Oh=0.055$ and $T=9.78$ does not establish a subcritical breakup threshold.

\noindent
Of the 83 simulations retained, 81 met the criterion for the decrease in deformation. The peak deformations in the two remaining cases were $0.00289$ and $0.00459$. By the end of each run, the decrease was still smaller than the prescribed margin. Both peaks were included in the regression. Section~\ref{sec:regression} examines the effect of excluding small peaks. The largest retained peak is $0.445$. We restrict the plotted predictions to approximately $D_{\max}\leq0.4$.

\noindent
In 72 of 83 runs, the peak was recorded after the field was removed. In 63 cases, the delay exceeded one output interval. In 49 of these, the increase $D_{\max}-D(\tp)$ also exceeded the difference of $0.004$ obtained in the mesh study of Section~\ref{sec:ver_forced}. Among cases with $T<1.5$ and a delayed peak, the median $D_{\max}/D(\tp)$ was $1.56$ for $\Oh<0.15$ (22 cases) and $1.19$ for $\Oh>0.5$ (16 cases). Since the sampling was non-uniform, these counts apply only to the cases considered.

\subsection{Regression of the peak deformation}
\label{sec:regression}

\noindent
The input parameters for the first 40 simulations were selected by Latin hypercube sampling \citep{McKay1979LHS}. Each input range was divided into equal intervals on the scale in Table~\ref{tab:ranges}, with one sample per interval. The peak deformation could be determined in 33 cases. In the remaining seven cases, the simulations were stopped when the drop reached the prescribed length limit. We refer to these records as truncated.

\noindent
A Gaussian process (GP) was used to interpolate the peak deformation and estimate the uncertainty in the prediction \citep{Sacks1989DACE,Rasmussen2006GPML}. The uncertainty in the prediction guided the choice of additional simulations \citep{Goncalves2020Surrogate}. In the initial fit, we assigned a provisional peak of $0.45$ to the seven truncated records. We then selected 15 pulses with a predicted peak below $0.4$ and a large standard deviation in the prediction. Five of these simulations also reached the length limit. All truncated records were excluded from subsequent fits.

\noindent
The next 15 pulses were selected using the ratio of the estimated standard deviation to the predicted peak. We chose five pulses with a large ratio in each of the ranges $0.08$--$0.15$, $0.15$--$0.25$ and $0.25$--$0.35$ of the predicted peak deformation. One simulation reached the length limit and two were excluded because of the thin thread or sheet described above. Thus, $33+10+12=55$ cases were used to fit the final model.

\noindent
To select the quantity to be fitted, we omitted each of the initial 33 cases in turn and predicted its peak deformation from the remaining cases. In this leave-one-out test, fitting $\ln D_{\max}$ gave a root-mean-square error (RMSE) of $0.018$ in $D_{\max}$. Fitting the untransformed peak, the ratio to the weak-field value $9\CaE/16$, or the logarithm of that ratio gave errors of $0.033$--$0.039$. We use $\ln D_{\max}$ for the final fit.

\noindent
Each input is scaled to $[0,1]$. We use a Mat\'ern covariance function of smoothness $5/2$ with a separate length scale for each input and an additive white-noise term. The length scale determines how rapidly the correlation decreases as the input varies. We standardise $\ln D_{\max}$ and maximise the marginal likelihood using scikit-learn \citep{Pedregosa2011Scikit}. The length scales for $\CaE$, $\Oh$, $\lambda$ and $T$ are $1.85$, $2.26$, $20$ and $1.52$, respectively.

\noindent
Let $m$ and $s$ be the conditional mean and standard deviation of $\ln D_{\max}$, including the fitted noise in the predictive variance. We report the median $\widehat D=\exp(m)$ and the pointwise band $[\exp(m-s),\exp(m+s)]$. At each set of inputs, this band extends one standard deviation on either side of the mean on the logarithmic scale. The discrepancies between numerical methods in Section~\ref{sec:crosscode} are a separate source of uncertainty.

\noindent
The first 15 pulses withheld from the fit were drawn at random over the full input ranges. Two exceeded the length limit and nine of the other 13 had $D_{\max}<0.1$. We used these results to decide how to treat truncated runs. For an independent test, we drew a further 15 pulses at random from those for which the model trained on 43 cases predicted peaks between $0.1$ and $0.4$. A peak was obtained in each case. Neither set was used to fit the GP.

\begin{table}[!ht]
\centering\small
\caption{Errors in peak deformation on withheld records. Relative RMSE is the root mean square of $(\widehat D-D_{\max})/D_{\max}$. The first set was used to decide how to treat truncated records. The second set was reserved for testing.}
\label{tab:surrogate}
\renewcommand{\arraystretch}{1.2}
\begin{tabular}{lrrrr}
\toprule
Set & Cases & RMSE & Maximum absolute error & Relative RMSE\\
\midrule
Development check & 13 & 0.0034 & 0.0067 & $5.9\%$\\
Independent test & 15 & 0.0095 & 0.0300 & $3.8\%$\\
Pooled & 28 & 0.0073 & 0.0300 & $4.9\%$\\
\bottomrule
\end{tabular}
\end{table}

\noindent
We compared the predictions for these two sets after each addition to the training data. With $\ln D_{\max}$ fitted in all three cases, the RMSE in $D_{\max}$ decreased from $0.0237$ for 33 training cases to $0.0183$ for 43 and $0.0073$ for 55. Both the number of simulations and their input parameters changed between fits. Although the fitted length scale for $\lambda$ reached its upper bound, omitting $\lambda$ increased the combined RMSE from $0.0073$ to $0.0166$.

\begin{figure}[!ht]
\centering
\includegraphics[width=\textwidth]{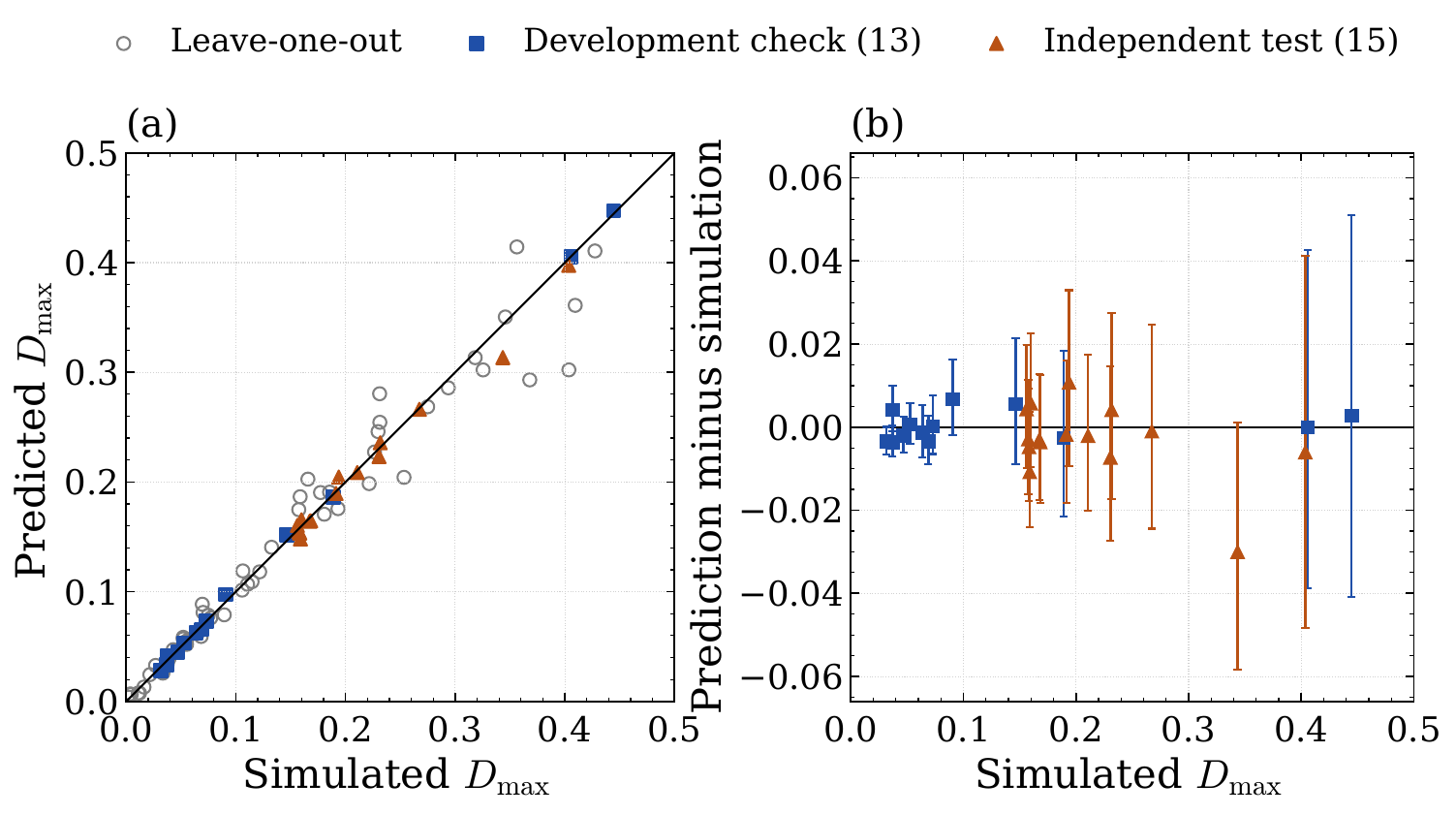}
\caption{(a) Leave-one-out predictions for the 55 training cases and predictions for the two withheld sets. The line denotes equality. (b) Predicted minus computed peak deformation for the withheld cases. The ends of each bar give the differences between the limits of the GP prediction band and the computed peak.}
\label{fig:surrogateTest}
\end{figure}

\noindent
Table~\ref{tab:surrogate} and Figure~\ref{fig:surrogateTest} show the errors. The largest error in the independent test set occurs at $\CaE=0.210$, $\Oh=0.058$ and $T=2.35$, where the predicted and computed peaks are $0.313$ and $0.343$, respectively. Of the 28 withheld peaks, one lies within $0.02$ of $0.1$, four lie within the same distance of $0.2$ and none lies within this distance of $0.3$. Only one prediction lies on the opposite side of a prescribed level from the simulated peak. In this case, the simulated peak is $0.194$ and the predicted peak is $0.205$. All 28 observations fall inside the pointwise band. However, the accuracy of the predicted pulse duration for $D_s=0.3$ cannot be assessed from these cases alone.

\noindent
The leave-one-out RMSE over the 55 training cases is $0.0245$, with a largest error of $0.1015$. Several of the additional simulations were carried out near the limits of the parameter ranges. When one of these cases is omitted, few cases with similar input parameters may remain. When the three training peaks below $0.01$ are excluded, the RMSE is $0.0081$ for the independent test set and $0.0069$ for both sets combined. We retain the model fitted to all 55 training cases.

\noindent
For each of the 15 truncated records, we evaluated the GP for a pulse ending at the time the simulation was stopped. The predicted peak exceeded $0.4$ in 12 cases. In the other three, the predicted peaks ranged from $0.34$ to $0.37$, although the drops had already exceeded these deformations when the simulations were stopped. The GP can therefore underestimate the peak deformation near the upper limit of the range considered.

\subsection{Pulse duration at a prescribed deformation}
\label{sec:pd_map}

\begin{figure}[!ht]
\centering
\includegraphics[width=\textwidth]{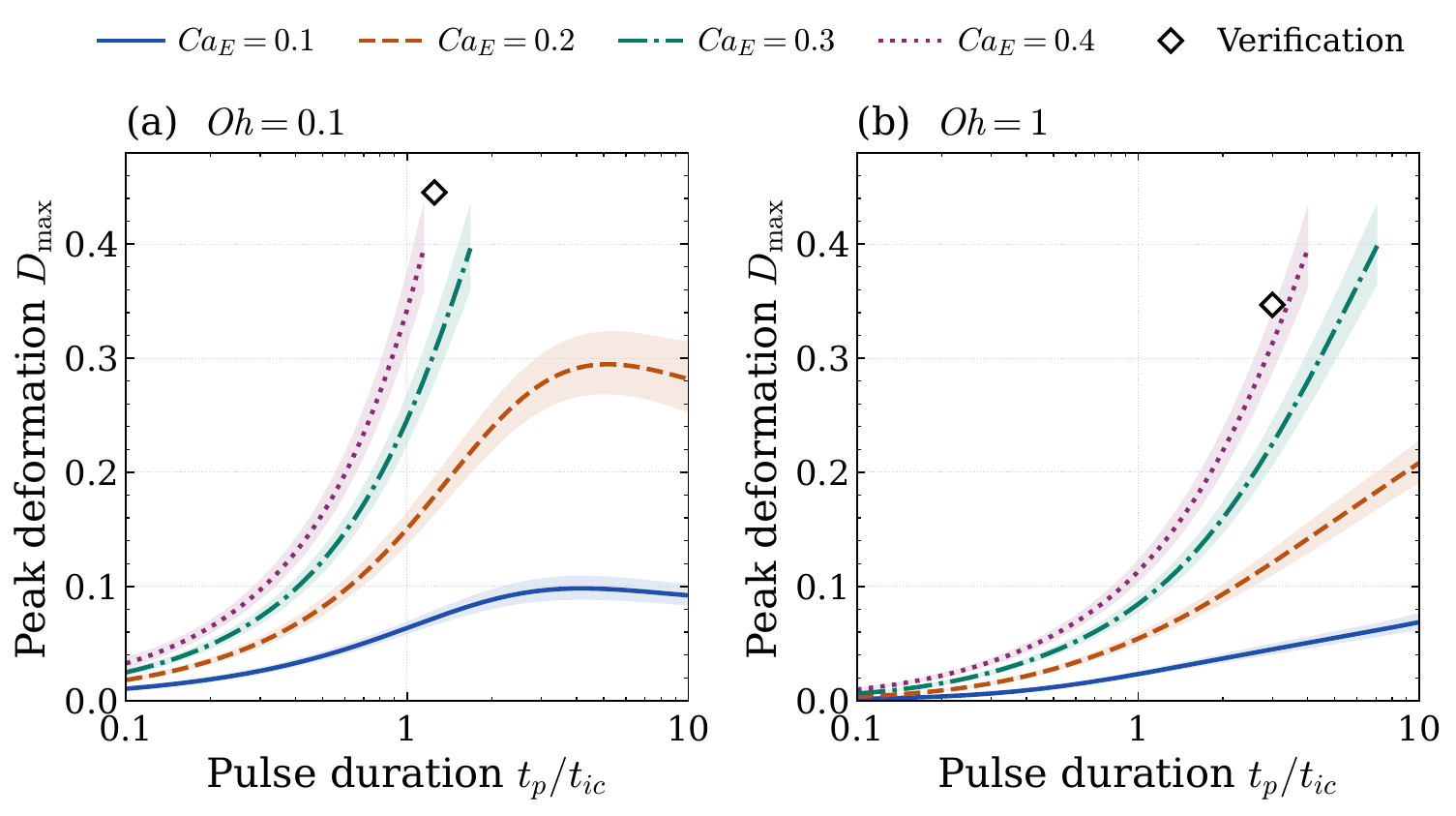}
\caption{Median GP predictions and pointwise bands versus pulse duration at $\lambda=0.1$. Diamonds denote the two OpenFOAM verification peaks at $\CaE=0.4$. Each curve is plotted up to the last point before the predicted peak exceeds $0.4$. The diamond for the inertial pulse lies beyond this limit.}
\label{fig:peakAgainstPulse}
\end{figure}

\noindent
Figure~\ref{fig:peakAgainstPulse} shows the variation of the predicted peak deformation with pulse duration for two Ohnesorge numbers at $\lambda=0.1$. For $\CaE=0.1$ and $\Oh=0.1$, the predicted peak reaches $0.098$ before falling slightly to $0.092$ at $T=10$. Both exceed the steady value of about $0.069$. At $\Oh=1$ the prediction is $0.069$ at $T=10$. Inertial overshoot can thus raise the maximum even when a steady shape exists.

\noindent
For long pulses, the predicted peak sometimes decreases slightly with increasing pulse duration. Two pulses of equal strength give identical deformation histories until the shorter pulse ends. Since the drop may continue to elongate after switch-off, this agreement alone does not determine which peak is larger. We show the unadjusted predictions in Figure~\ref{fig:peakAgainstPulse}. To assess the effect of these decreases, we calculated the running maximum of the predicted peak over 401 logarithmically spaced durations. At each duration we retained the largest value obtained so far. With this adjustment, the predicted peaks for the withheld cases changed by at most $0.0004$ and the pooled RMSE increased from $0.00733$ to $0.00734$. At $\CaE=0.2$, $\Oh=0.1$, $\lambda=0.1$ and $T=10$ the same adjustment raises the prediction from $0.282$ to $0.295$.

\begin{figure}[!ht]
\centering
\includegraphics[width=\textwidth]{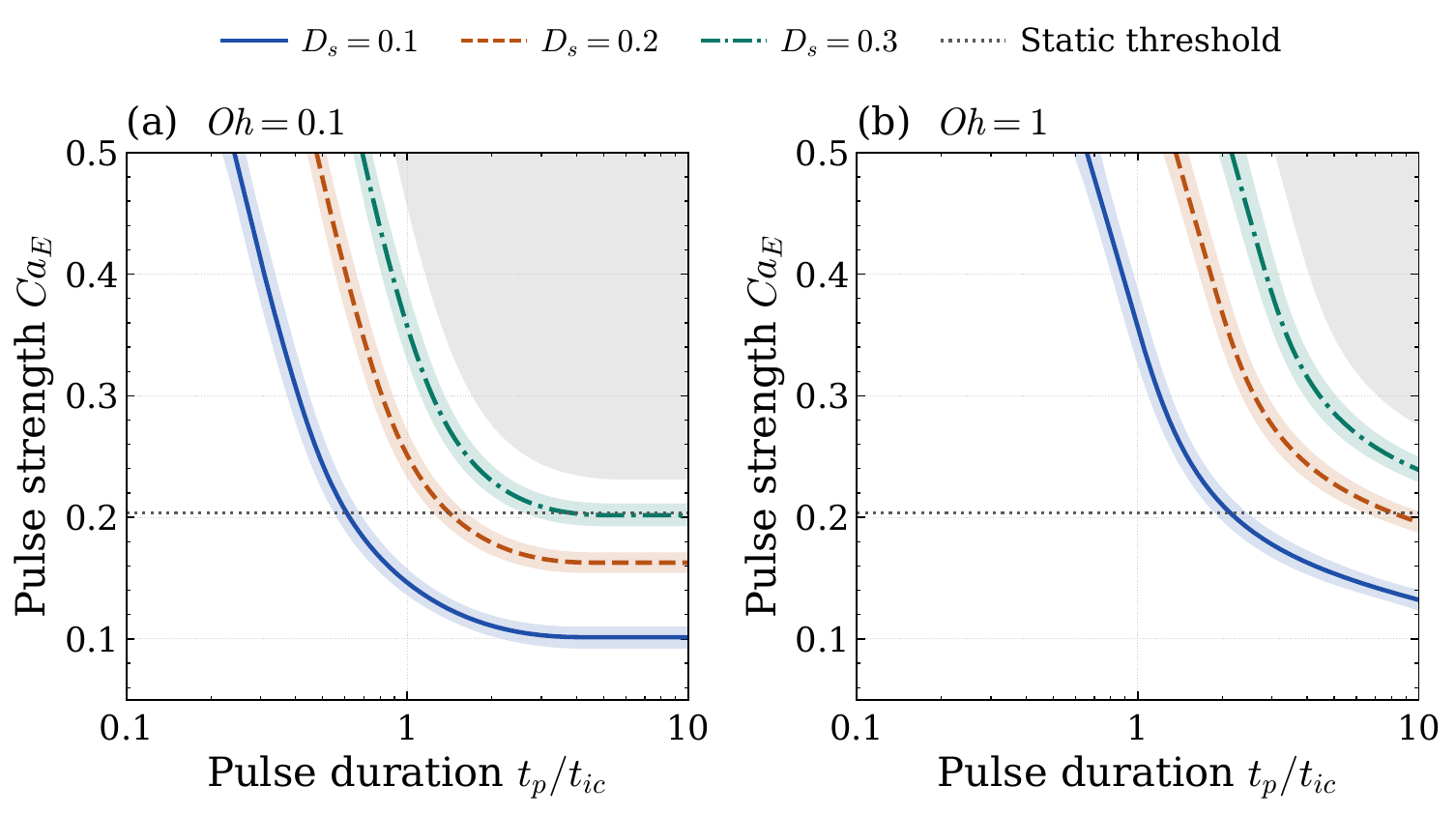}
\caption{Shortest predicted pulse durations for three prescribed deformations at $\lambda=0.1$. Each coloured region extends between the durations obtained from the two limits of the pointwise prediction band. Grey denotes a running maximum above $0.4$. The dotted line marks the steady threshold $\CaE=0.204$ \citep{dubashMestel2007jfm}.}
\label{fig:contours}
\end{figure}

\noindent
For fixed $\CaE$, $\Oh$ and $\lambda$, we seek the shortest pulse for which the predicted peak deformation reaches or exceeds a prescribed value $D_s$. We refer to this duration as the first crossing and denote its dimensionless value by $T_s$,
\begin{equation}
T_s=\inf\{T\in[0.1,10]\mid\widehat D(T)\geq D_s\}.
\label{eq:crossing}
\end{equation}
If the predicted peak remains below $D_s$ throughout the sampled range, no crossing is reported. The contours in Figure~\ref{fig:contours} were obtained from the running maximum described above. For Table~\ref{tab:crossings}, we located the first interval on the logarithmic grid in which the predicted peak reached $D_s$. We then solved $\widehat D(T_s)=D_s$ within this interval. We repeated this calculation at both limits of the prediction band. The resulting range indicates the sensitivity of the estimated duration to the predicted peak. It is not a simultaneous confidence interval for the contour.

% The rows of the table are generated by scripts/analysis.py and stored as the macro \crossingRows.
% Rows of the crossings table. Written by journal/scripts/analysis.py.
\newcommand{\crossingRows}{%
0.25 & 0.1 & 0.49 & 1.00 & 1.64 & 1.46--1.86 \\
0.30 & 0.1 & 0.41 & 0.81 & 1.23 & 1.11--1.36 \\
0.40 & 0.1 & 0.31 & 0.60 & 0.88 & 0.81--0.97 \\
0.50 & 0.1 & 0.24 & 0.47 & 0.69 & 0.64--0.75 \\
\midrule
0.25 & 1 & 1.50 & 3.74 & 7.97 & 6.55--9.97 \\
0.30 & 1 & 1.20 & 2.60 & 4.44 & 3.90--5.08 \\
0.40 & 1 & 0.88 & 1.81 & 2.86 & 2.58--3.17 \\
0.50 & 1 & 0.66 & 1.36 & 2.15 & 1.93--2.43 \\
}

\begin{table}[!ht]
\centering\small
\caption{Shortest dimensionless pulse duration $T_s=\tp/\tic$ predicted by the GP for each prescribed deformation at $\lambda=0.1$. The last column gives the durations obtained from the upper and lower limits of the prediction band for $D_s=0.3$.}
\label{tab:crossings}
\renewcommand{\arraystretch}{1.15}
\begin{tabular}{ccrrrr}
\toprule
$\CaE$ & $\Oh$ & $D_s=0.1$ & $D_s=0.2$ & $D_s=0.3$ & Band crossings at $0.3$\\
\midrule
\crossingRows
\bottomrule
\end{tabular}
\end{table}

\noindent
The two pulses of Section~\ref{sec:crosscode} were also excluded from the fit. For the inertial pulse, the predicted peak of $0.433$ and the computed peak of $0.445$ both exceed the nominal range of the regression. For the viscous pulse, the GP predicts $0.313$, whereas both solvers give $0.347$ to three decimal places. The computed peak exceeds the upper limit of the prediction band ($0.341$). The error of $0.034$ is larger than any of the errors in Table~\ref{tab:surrogate}.

\noindent
The deformation history of the viscous drop also provides a check on the duration predicted for a prescribed deformation. If the field is removed at time $t$, the maximum deformation over the entire record cannot be smaller than $D(t)$. At $t/\tic=2.80$ the viscous verification run gives $D=0.319$ in OpenFOAM and $0.317$ in Basilisk. However, the GP predicts a peak of $0.295$ for a pulse of that duration. Both codes first record $D>0.3$ at $2.65\,\tic$, so the limiting duration for this case is at most $2.65\,\tic$, compared with the median estimate of $2.86\,\tic$. If the drop continues to elongate after the field is removed, an even shorter pulse may be sufficient. Likewise, both records already exceed $0.2$ at $1.80\,\tic$. If the deformation must remain below a prescribed value, the pulse duration obtained from Table~\ref{tab:crossings} should therefore be checked independently.

%%%%%%%%%%%%%%%%%%%%%%%%%%%%%%%%%%%%%%%%%%%%%%%%%%%%%%%%%%%%%%%%%%

%%%%%%%%%%%%%%%%%%%%%%%%%%%%%%%%%%%%%%%%%%%%%%%%%%%%%%%%%%%%%%%%%%
\section{Discussion}
\label{sec:discussion}

\subsection{Electric impulse and the delayed peak}
\label{sec:disc_kinds}

\noindent
At $\Oh=0.1$ the duration required to reach a given deformation falls approximately in inverse proportion to the electric capillary number. In Table~\ref{tab:crossings}, doubling $\CaE$ from $0.25$ to $0.5$ reduces the predicted duration for $D_s=0.1$ from $0.49$ to $0.24$. For $D_s=0.2$ the corresponding durations are $1.00$ and $0.47$. This dependence suggests expressing the peak deformation in terms of the dimensionless electric impulse
\begin{equation}
I=\CaE T=\frac{\varepsilon_c E^2\tp}{\sqrt{\rho_c\gamma a}} .
\label{eq:impulse}
\end{equation}
The numerator is the product of the electric stress scale $\varepsilon_c E^2$ and the pulse duration. Since the electric forces at the two poles act in opposite directions, the drop elongates without a net change in its linear momentum. At $\Oh=1$, the product $\CaE T_s$ for $D_s=0.2$ falls from $0.94$ to $0.68$ over the same range of field strengths. For this more viscous case, the impulse alone is therefore insufficient to determine the peak deformation.

\begin{figure}[!ht]
\centering
\includegraphics[width=\textwidth]{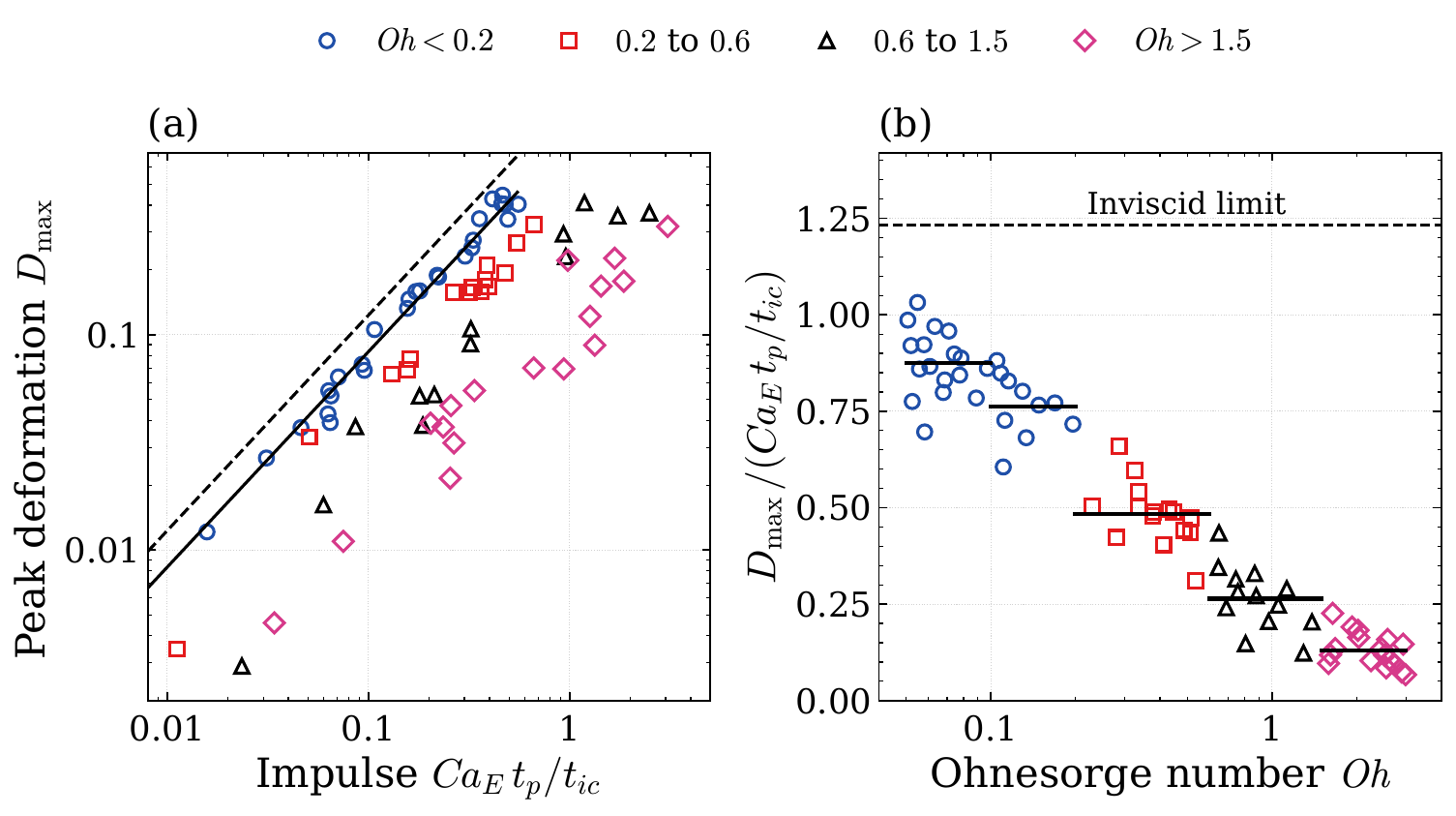}
\caption{Peak deformation in the 72 simulations in which the maximum was recorded after the field was removed. (a) Peak deformation versus dimensionless impulse. The solid line is $D_{\max}=0.834I$ and the dashed line is the inviscid short-pulse limit. (b) The ratio $D_{\max}/I$ versus $\Oh$. Horizontal lines give the mean ratio in each range of the Ohnesorge number. The lowest range is divided at $\Oh=0.1$. The dashed line is the inviscid limit.}
\label{fig:impulseScaling}
\end{figure}

\noindent
Figure~\ref{fig:impulseScaling} shows how the computed peak deformation varies with the electric impulse. Among the 27 delayed peaks at $\Oh<0.2$, $I$ ranges from $0.016$ to $0.56$. The ratio $D_{\max}/I$ ranges from $0.61$ to $1.03$, with mean $0.834$ and sample standard deviation $0.100$. Its mean is $0.876$ for the 17 cases below $\Oh=0.1$ and $0.763$ for the other ten. Restricting the comparison to $T<0.5$ gives a mean of $0.828$ in 12 cases. Requiring both an increase greater than $0.004$ and a delay longer than one output interval gives a mean of $0.849$ in 25 of the original 27 cases.

\noindent
For a given drop at $\Oh<0.2$, pulses with similar $E^2\tp$ therefore tend to produce similar peak deformations. However, the mean value of $D_{\max}/I$ depends on the range of viscosities, field strengths and durations considered. It applies only to drops that continue to elongate after the pulse, a condition that may be unknown when selecting the pulse duration.

\subsection{Inviscid and creeping-flow limits}
\label{sec:disc_models}

\noindent
To first order in the electric capillary number, the steady deformation of a conducting drop is $D_e=9\CaE/16$ \citep{okonskiThacher1953,allanMason1962}. In the second mode of oscillation, the drop alternates between prolate and oblate shapes. For two inviscid liquids of equal density, the angular frequency of this mode is \citep{lamb1932}
\begin{equation}
\omega^2=\frac{24\gamma}{5\rho_c a^3},\qquad \Omega=\omega\tic=\sqrt{24/5}.
\label{eq:omega}
\end{equation}
When the field is applied at $t=0$ and held constant, the linear solution is $D_e(1-\cos\omega t)$. For a rectangular pulse, the response to a second step applied at $t=\tp$ is subtracted from the first. After the field is removed, the deformation is
\begin{equation}
D(t)=2D_e\sin(\omega\tp/2)\sin[\omega(t-\tp/2)] .
\end{equation}
For $\omega\tp<\pi$ the first maximum occurs at $\tp/2+\pi/(2\omega)$. For longer pulses, the deformation reaches $2D_e$ while the field is still applied. The largest deformation over both intervals is therefore
\begin{equation}
D_{\max}^{(i)}=2D_e
\begin{cases}
\sin(\Omega T/2),&\Omega T\leq\pi,\\
1,&\Omega T>\pi.
\end{cases}
\label{eq:oscillator}
\end{equation}
For $\Omega T\ll1$, the peak is $D_{\max}^{(i)}\simeq(9\Omega/16)I=1.232I$. In contrast, the deformation at switch-off grows quadratically with duration, $D(\tp)\simeq D_e(\Omega T)^2/2$. Thus the linear model predicts $D_{\max}/D(\tp)\simeq2/(\Omega T)$ for short pulses. Although the deformation at the end of a short pulse is small, the liquid is still moving towards the poles and the drop continues to elongate.

\noindent
In creeping flow the drop approaches $D_e$ with the time constant in Equation~\eqref{eq:tauES} and relaxes monotonically when the field is removed. Its maximum occurs at switch-off,
\begin{equation}
D_{\max}^{(v)}=D_e[1-\exp(-\tp/\tau)].
\label{eq:relaxation}
\end{equation}
For $\tp\ll\tau$, the peak deformation is again proportional to $I$. The coefficient $9\tic/(16\tau)$ now depends on the viscosities of both liquids. The time of the peak distinguishes the two limits for a short pulse. In creeping flow the peak occurs at the end of the pulse, whereas in the inviscid limit it occurs later.

\begin{figure}[!ht]
\centering
\includegraphics[width=\textwidth]{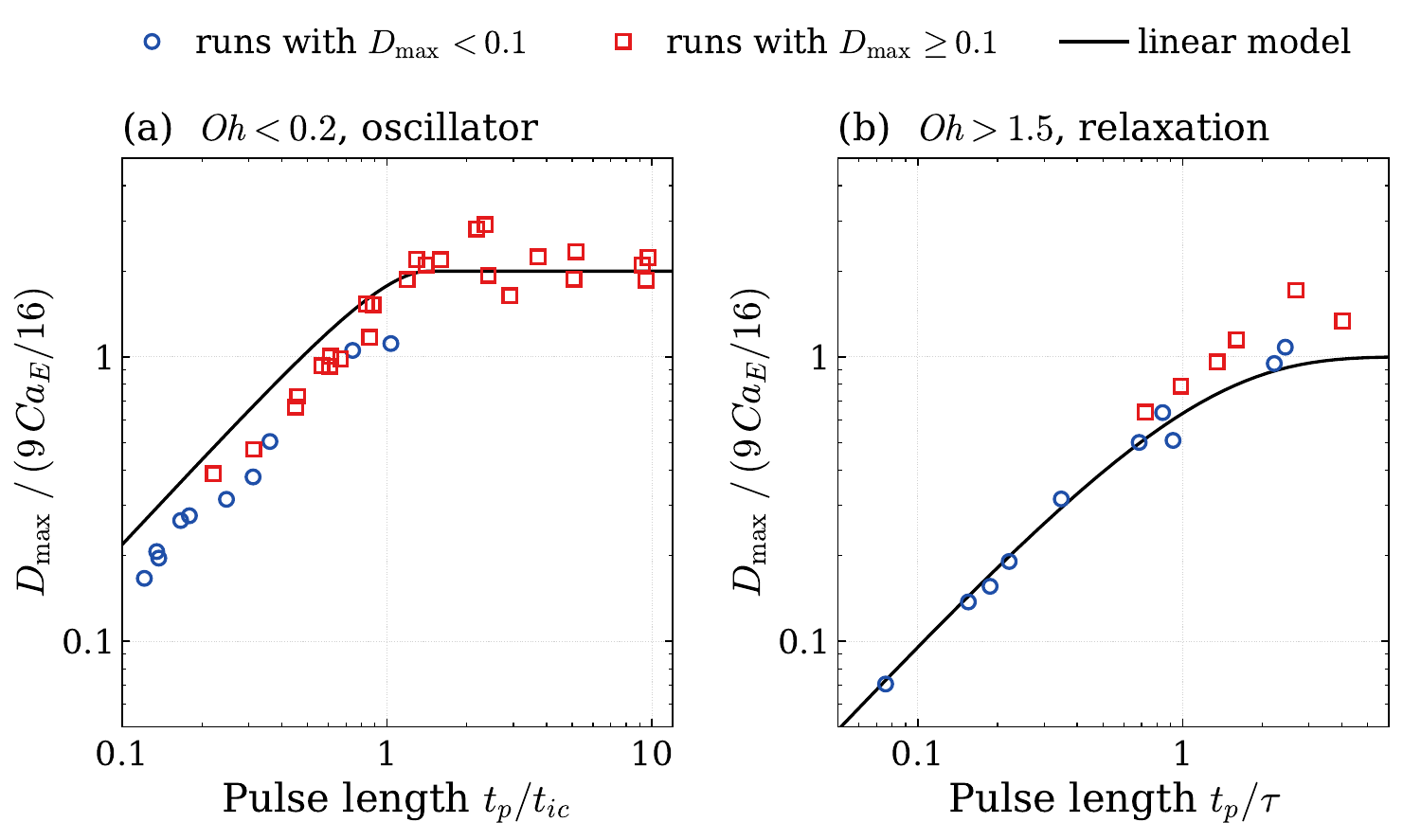}
\caption{Simulated peak divided by the steady weak-field deformation $D_e$. (a) The 35 cases with $\Oh<0.2$ and the inviscid prediction of Equation~\eqref{eq:oscillator}. (b) The 16 cases with $\Oh>1.5$ and the creeping-flow prediction of Equation~\eqref{eq:relaxation}. We omit peaks below $0.01$ in all linear-model comparisons.}
\label{fig:limitModels}
\end{figure}

\noindent
The three peak deformations below $0.01$ are of the same order as the variation with mesh size in the weak-field test. We use the remaining 80 records for the linear-model comparisons. In Figure~\ref{fig:limitModels}(a) the computed peaks for the ten slightly deformed drops ($D_{\max}<0.1$) are $0.56$--$0.73$ times the inviscid predictions. The mean ratio drops from $0.70$ to $0.61$ between the five cases below $\Oh=0.1$ and the five above it. For the 12 short pulses with $\Oh<0.2$ and $T<0.5$, the delay is $0.42$--$0.68\,\tic$, comparable to the inviscid prediction $(0.717-T/2)\tic$. The eight low-$\Oh$ peaks reached during forcing occur between $1.75$ and $2.70\,\tic$, later than the inviscid half-period of $1.43\,\tic$.

\noindent
Nine of the 25 larger peaks in Figure~\ref{fig:limitModels}(a) exceed the inviscid prediction. All nine have $T>1.2$. As the poles sharpen, the local electric stress changes with the shape, whereas the forcing in Equation~\eqref{eq:oscillator} is evaluated on the sphere. At high $\Oh$ the linear relaxation model predicts the smaller peak deformations to within about $20\%$, but the six larger peaks in Figure~\ref{fig:limitModels}(b) are $1.24$--$1.84$ times its prediction. Neither linear limit describes the loss of steady shapes near the critical field.

\subsection{Effect of viscous damping}
\label{sec:damping}

\noindent
Figure~\ref{fig:limitModels}(a) shows that the inviscid model overestimates the peak deformation of slightly deformed drops even at low $\Oh$. To account for viscous damping, we describe the drop as a damped oscillator following \citet{vivacqua2016}. The natural frequency is taken from Equation~\eqref{eq:omega}. The damping coefficient is chosen such that neglecting the acceleration gives the creeping-flow equation. With $u=t/\tic$, $b=\tau/\tic$ and primes denoting derivatives with respect to $u$, this gives
\begin{equation}
D''+\Omega^2 b D'+\Omega^2D =
\Omega^2D_e\,\mathbf{1}_{0<u<T},\qquad D(0)=D'(0)=0 .
\label{eq:damping}
\end{equation}
The function $\mathbf{1}_{0<u<T}$ is equal to one during the pulse and zero afterwards. The damping ratio $\Omega b/2$ follows from the two limiting solutions without fitting a coefficient to the simulations. When both liquids have low viscosities, the viscous layer near the interface also contributes to damping \citep{millerScriven1968}. This layer is not resolved in the present model.

\noindent
Equation~\eqref{eq:damping} is solved using the matrix exponential for the intervals during and after the pulse. The deformation $D$ and its rate of change $D'$ are continuous at the end of the pulse. If the deformation is still increasing at the end of the pulse and no earlier maximum has occurred, we follow the motion until $D'$ first vanishes. Otherwise we use the first maximum reached during the pulse. For a pulse short compared with both the oscillation and damping times, integrating Equation~\eqref{eq:damping} gives $D'(T)\simeq\Omega^2D_e T$. For an underdamped drop with $\zeta=\Omega b/2<1$, the subsequent free response gives
\begin{equation}
\frac{D_{\max}}{I}\simeq
\frac{9\Omega}{16}
\exp\!\left[-\frac{\zeta\arccos\zeta}{\sqrt{1-\zeta^2}}\right].
\label{eq:attenuation}
\end{equation}
With $v=u-T$, the leading term in the deformation after the pulse is proportional to
$e^{-\zeta\Omega v}\sin(\Omega\sqrt{1-\zeta^2}\,v)$, with its first maximum at $\Omega\sqrt{1-\zeta^2}\,v=\arccos\zeta$. The exponential factor in Equation~\eqref{eq:attenuation} accounts for the reduction in peak deformation due to viscous damping between the end of the pulse and the first maximum. It tends to unity as $\zeta$ tends to zero. The comparisons with the simulations use the solution of Equation~\eqref{eq:damping} for the actual pulse duration.

\begin{figure}[!ht]
\centering
\includegraphics[width=\textwidth]{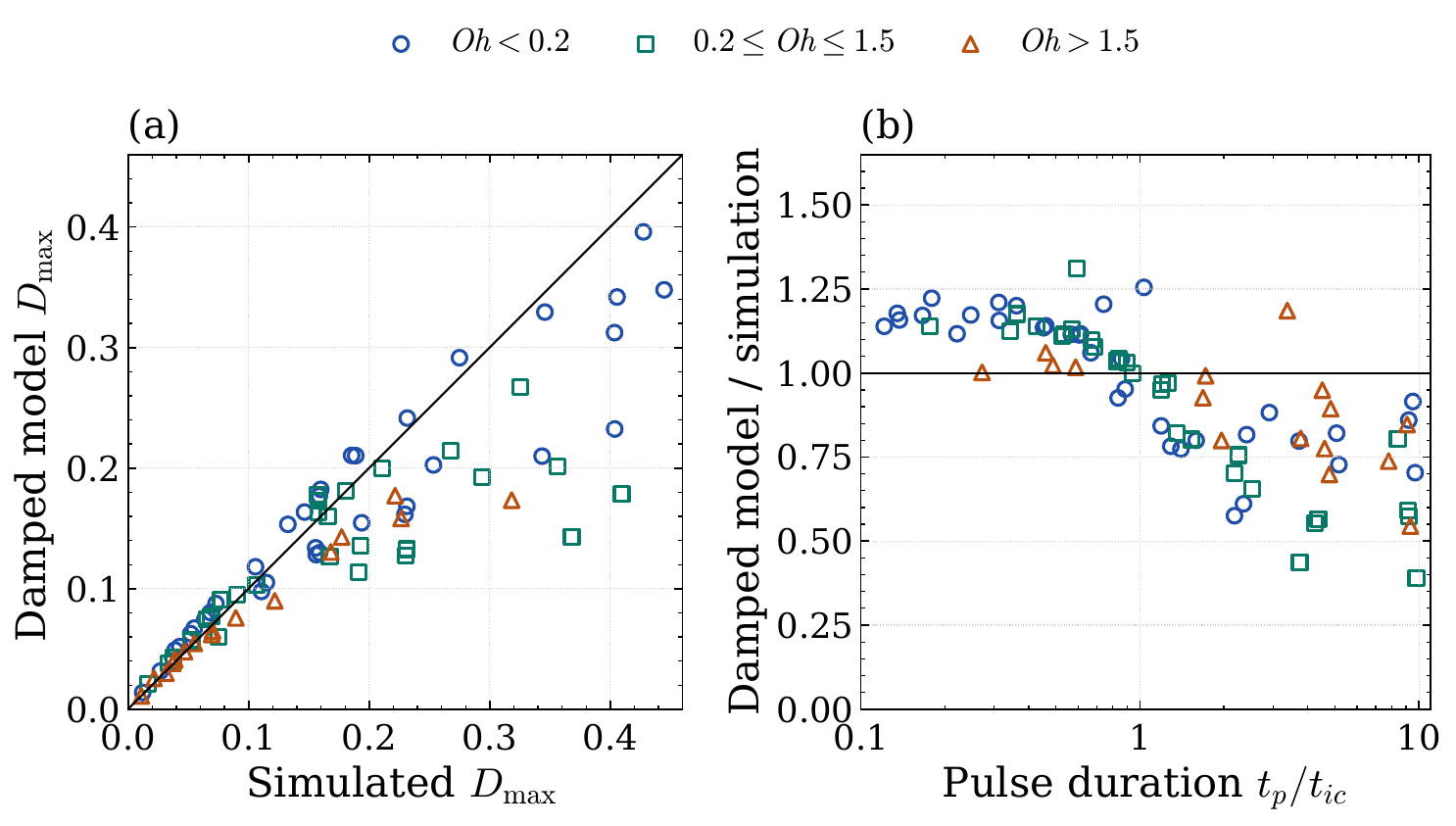}
\caption{Damped oscillator of Equation~\eqref{eq:damping} compared with 80 simulated peaks. (a) Model prediction versus simulation. (b) Ratio of predicted to simulated peak versus pulse duration. The lines mark equality. Colours and symbols distinguish the three viscosity ranges.}
\label{fig:damping}
\end{figure}

\noindent
For the 31 cases with $0.01\leq D_{\max}<0.1$, the RMSE in peak deformation is $0.135$ for the inviscid model, $0.041$ for the creeping-flow model and $0.0079$ for the damped oscillator. These errors include the full range of viscosities. For the ten cases with $\Oh<0.2$, including viscous damping reduces the RMSE of the inviscid model from $0.0274$ to $0.0099$. For the ten cases with $\Oh>1.5$, the creeping-flow model and the damped oscillator give similar errors of $0.0056$ and $0.0054$, respectively.

\noindent
For the 49 peaks at or above $0.1$, the damped model has an RMSE of $0.0778$. Figure~\ref{fig:damping} shows the tendency to underestimate large responses. Since the cases were grouped according to the simulated peak, these errors cannot be used to select a model before the peak is known.

\noindent
For the 15 independent test cases, the inviscid and creeping-flow models give RMSEs of $0.112$ and $0.102$, respectively. The corresponding values for the damped oscillator and the GP are $0.0594$ and $0.0095$. The test set contains mainly moderate and large deformations, for which the linear models are less accurate.

\subsection{Effect of the initial drop radius on the peak deformation}
\label{sec:disc_size}

\noindent
At fixed field strength, pulse duration and liquid properties, $\CaE\propto a$ while $T\propto a^{-3/2}$ and $\Oh\propto a^{-1/2}$. In the inviscid limit, the pulse lasts at least half an oscillation period for sufficiently small drops, and $D_{\max}^{(i)}=2D_e\propto a$. For large drops, the pulse is short compared with the oscillation period and the dimensionless impulse decreases as $a^{-1/2}$. The maximum deformation thus occurs at an intermediate radius.

\noindent
Let $x=\omega\tp/2$. In the interval $0<x<\pi/2$, the peak deformation varies with radius as $a\sin x$, where $\mathrm{d}x/\mathrm{d}a=-3x/(2a)$. The stationary point satisfies
\begin{equation}
\sin x-\tfrac32x\cos x=0,\qquad
\tan x_*=\tfrac32x_* .
\label{eq:radiusRoot}
\end{equation}
Since $\tan x/x$ increases from one to infinity on this interval, the positive root $x_*=0.9674$ is unique. Substituting Equation~\eqref{eq:omega} gives
\begin{equation}
T_*=\frac{2x_*}{\Omega}=0.8831,\qquad
a_*=\left(\frac{\gamma\tp^2}{\rho_c T_*^2}\right)^{1/3}
\simeq 1.086\left(\frac{\gamma\tp^2}{\rho_c}\right)^{1/3}.
\label{eq:optimalRadius}
\end{equation}
Here $a_*$ is the initial radius that maximises the linear inviscid response. In this model, the field strength affects the magnitude of the deformation but has no effect on the radius at which it is largest. Finite viscosity and the dependence of the electric traction on shape can both shift this radius.

\noindent
To examine how the predicted peak deformation varies with the initial radius, we take $\rho_c=\rho_d=1000~\mathrm{kg\,m^{-3}}$, $\mu_c=10~\mathrm{mPa\,s}$, $\mu_d=1~\mathrm{mPa\,s}$, $\gamma=25~\mathrm{mN\,m^{-1}}$ and $\varepsilon_c=2.2\varepsilon_0$, where $\varepsilon_0$ is the vacuum permittivity. These properties represent a water drop in oil with the two densities taken to be equal. We assume fast charging throughout the size range. At $1000~\mathrm{kV\,m^{-1}}$ the input ranges cover radii of $64$--$642~\mu\mathrm{m}$, with the static threshold at $262~\mu\mathrm{m}$.

\begin{figure}[!ht]
\centering
\includegraphics[width=\textwidth]{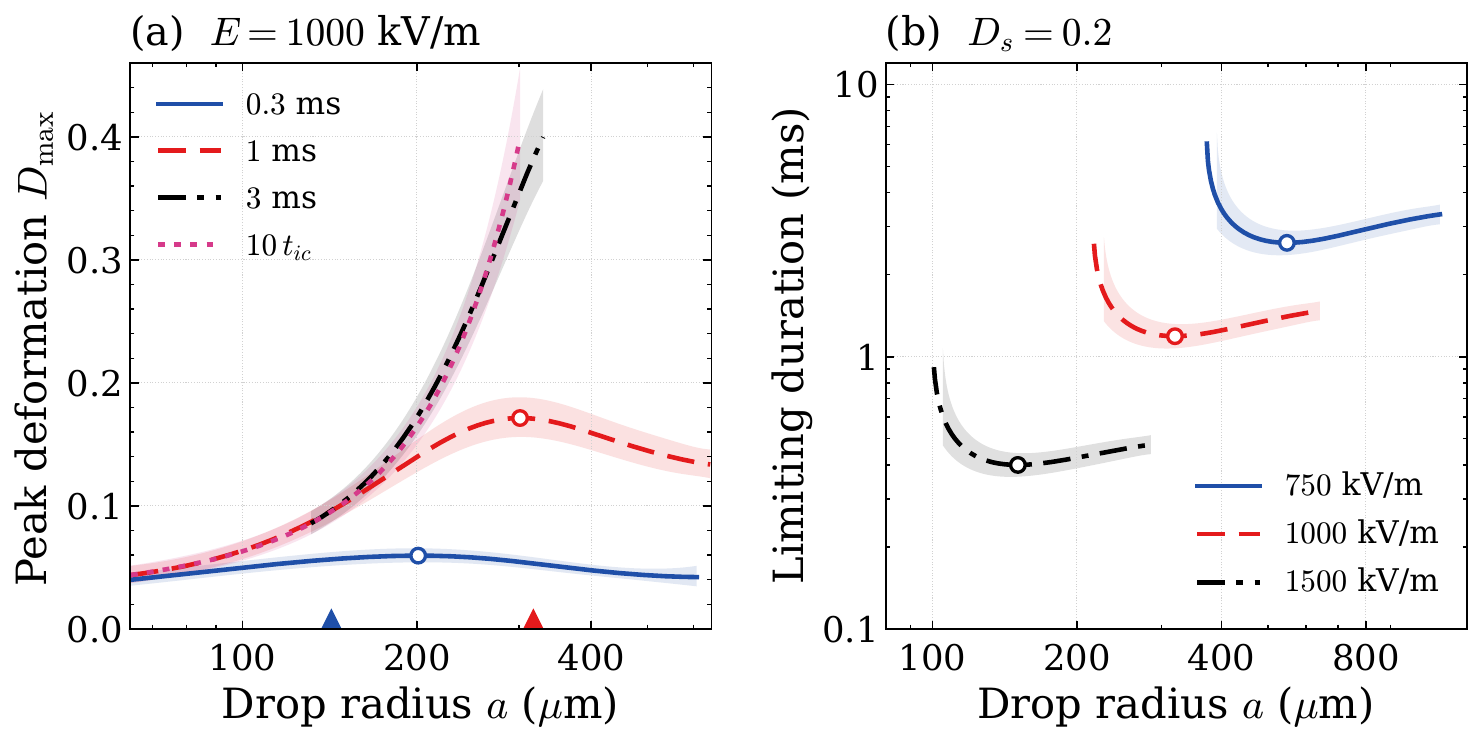}
\caption{Predicted effect of initial radius at fixed liquid properties. (a) Median peak deformation for three fixed pulse durations in milliseconds and for $T=10$ at each radius. Open circles mark interior maxima for $0.3$ and $1$ ms. Triangles on the baseline mark the corresponding inviscid radii from Equation~\eqref{eq:optimalRadius}. Curves are restricted to the input ranges and predicted peaks up to $0.4$. (b) First crossing of $D_s=0.2$ in dimensional time at three fields. Open circles mark minima. Shading shows pointwise bands in (a) and the span of their first crossings where both exist in (b).}
\label{fig:dropSize}
\end{figure}

\noindent
For a $1$ ms pulse, Figure~\ref{fig:dropSize}(a) gives a maximum of $0.171$ at a radius of $301~\mu\mathrm{m}$, compared with $0.134$ at the largest radius. The inviscid prediction of $318~\mu\mathrm{m}$ lies within the broad region from about $265$ to $346~\mu\mathrm{m}$ over which the median response reaches at least $98\%$ of its maximum. For $0.3$ ms the median reaches $0.060$ at $201~\mu\mathrm{m}$, with a corresponding region of $163$--$244~\mu\mathrm{m}$. The inviscid value of $142~\mu\mathrm{m}$ lies outside this region. The smaller drops have higher $\Oh$, so the inviscid approximation becomes less appropriate as the pulse shortens. The $98\%$ criterion indicates how much the radius can vary with little change in the predicted peak. The resulting range of radii is not a confidence interval.

\noindent
Evaluating the damped model on the same radius grid shifts the maximum from $142$ to $157~\mu\mathrm{m}$ at $0.3$ ms and from $318$ to $340~\mu\mathrm{m}$ at $1$ ms. Damping thus moves the maximum towards the GP estimate for the shorter pulse and away from it for the longer one. For the $1$ ms pulse, the inviscid model and the GP give similar radii but different peak deformations. The inviscid model gives a maximum deformation of $0.229$, compared with $0.183$ for the damped model and $0.171$ for the GP. An independent check of the predicted radius would require a series of simulations in which only the initial radius is varied.

\noindent
Figure~\ref{fig:dropSize}(b) shows how the shortest pulse duration required to reach $D_s=0.2$ varies with the initial drop radius. For each of 481 logarithmically spaced radii, the first crossing is obtained by interpolation on a 401-point grid in $\ln T$. At $750$, $1000$ and $1500~\mathrm{kV\,m^{-1}}$ the minimum predicted durations are $2.62$, $1.19$ and $0.40$ ms at radii of approximately $548$, $320$ and $151~\mu\mathrm{m}$, respectively. The corresponding capillary numbers lie between $0.24$ and $0.27$, and $T_s$ between $1.02$ and $1.08$. If both groups were constant, the radius would scale as $E^{-2}$ and the duration as $E^{-3}$. Doubling the field here reduces the predicted minimum duration by a factor of $6.5$. The Ohnesorge number varies with the radius, so the two scaling relations hold only approximately.

\subsection{Scope of the predictions}
\label{sec:disc_limits}

\noindent
For a drop initially at rest, the single-pulse solution also describes the start of a pulse train up to the application of the second pulse. If the second pulse starts after the time of the first maximum, the drop has already reached the peak deformation predicted for the isolated pulse. A subsequent pulse can reinforce or oppose residual motion, depending on phase \citep{vivacqua2016}. The dependence on $E^2\tp$ for a short isolated pulse therefore cannot determine the threshold for periodic excitation \citep{kostin2026a}.

\noindent
The calculations assume an isolated axisymmetric drop, equal densities, negligible gravity and abrupt switching. The second-mode frequency for unequal densities varies as $(3\rho_d+2\rho_c)^{-1/2}$ at fixed radius and interfacial tension \citep{lamb1932}. According to this linear relation, increasing the drop density by $20\%$ from the equal-density value reduces the frequency by $5.5\%$. Finite rise times, slower charging, neighbouring drops and changes in interfacial properties can alter the forcing. The results describe deformation within the sampled domain and do not predict rupture, coalescence efficiency or separator performance.

%%%%%%%%%%%%%%%%%%%%%%%%%%%%%%%%%%%%%%%%%%%%%%%%%%%%%%%%%%%%%%%%%%

%%%%%%%%%%%%%%%%%%%%%%%%%%%%%%%%%%%%%%%%%%%%%%%%%%%%%%%%%%%%%%%%%%
\FloatBarrier
\section{Conclusions}
\label{sec:conclusions}

\noindent
Axisymmetric volume-of-fluid simulations were performed to determine how far a conducting drop elongated during and after a single rectangular electric pulse. In 72 of the 83 cases retained, the maximum deformation was recorded after the field was removed. In 49 cases, the delay exceeded one output interval and the increase in deformation exceeded the variation of $0.004$ observed in the weak-field mesh study.

\noindent
For short pulses, the inviscid model showed that the deformation at switch-off was proportional to the square of the pulse duration. Its rate of change, however, was proportional to the pulse duration. As the liquid continued to move towards the poles after switch-off, the peak deformation also varied linearly with the pulse duration.

\noindent
For $\Oh<0.2$ and a peak after switch-off, the mean ratio of the peak deformation to the electric impulse $\CaE\tp/\tic$ was $0.83$, with a sample standard deviation of $0.10$. The mean was below the inviscid short-pulse limit of $1.23$. For small deformations, the predictions were improved by including viscous damping. The damping coefficient was obtained from the inviscid frequency and the relaxation time in creeping flow. At larger deformations, the damped model generally underestimated the peak. The model neglected the change in electric stress as the drop elongated.

\noindent
The root-mean-square error in the peak deformation predicted by Gaussian-process regression was $0.0095$ for the 15 independent test cases. However, for the viscous pulse used to compare the two solvers, the regression overestimated the duration required to reach a deformation of $0.3$. The predicted duration was $2.86\,\tic$, whereas both solvers recorded a deformation above this level at $2.65\,\tic$.

\noindent
For small drops, the capillary pressure was large compared with the electric stress. For large drops, the pulse was short compared with the period of oscillation. The largest deformation was therefore predicted at an intermediate radius $a_*$. In the inviscid model, the maximum occurred at $\tp/\tic=0.883$, giving $a_*\propto\tp^{2/3}$. For a $1$ ms pulse, the predicted radius was close to that obtained from the regression. For a $0.3$ ms pulse, the inviscid model gave a smaller radius than the regression. The dependence on radius could be tested experimentally by subjecting drops of different sizes to the same pulse and measuring their peak deformations.

%%%%%%%%%%%%%%%%%%%%%%%%%%%%%%%%%%%%%%%%%%%%%%%%%%%%%%%%%%%%%%%%%%

%%%%%%%%%%%%%%%%%%%%%%%%%%%%%%%%%%%%%%%%%%%%%%%%%%%%%%%%%%%%%%%%%%
\backmatter

%%%%%%%%%%%%%%%%%%%%%%%%%%%%%%%%%%%%%%%%%%%%%%%%%%%%%%%%%%%%%%%%%%
\bmhead{Data availability}
%%%%%%%%%%%%%%%%%%%%%%%%%%%%%%%%%%%%%%%%%%%%%%%%%%%%%%%%%%%%%%%%%%
\noindent
The simulation inputs, deformation histories, case outcomes and original regression scripts are stored in the project repository at \url{https://github.com/cloner0110/paper-conducting-drop}. The simulations were performed with commit \texttt{d25e18e} of interDielectricFoam, available at \url{https://github.com/cloner0110/interDielectricFoam}. The accompanying scripts use the recorded deformation histories to compare the linear models, estimate pulse durations and calculate the effect of drop size.

%%%%%%%%%%%%%%%%%%%%%%%%%%%%%%%%%%%%%%%%%%%%%%%%%%%%%%%%%%%%%%%%%%
\bmhead{Conflict of interest statement}
%%%%%%%%%%%%%%%%%%%%%%%%%%%%%%%%%%%%%%%%%%%%%%%%%%%%%%%%%%%%%%%%%%
\noindent
The authors have no conflicts to disclose.

\bibliography{bibliography}

\end{document}